\pdfoutput=1
\documentclass[a4paper,11pt]{article}
\usepackage{jheppub}
\usepackage{amsthm}
\usepackage{mathrsfs}
\usepackage[x11names,svgnames,dvipsnames]{xcolor}
\usepackage{tikz}
\usepackage{parskip}
\usetikzlibrary{decorations.markings,arrows.meta}
\usepackage{multirow}
\usepackage{eqparbox}
\usepackage[section]{placeins}
\usepackage{mathtools}
\usepackage{twemojis}
\usepackage{float}
\usepackage{fontawesome5}
\usepackage{cleveref}

\definecolor{githubpurple}{HTML}{6F42C1}
\newcommand{\githubrepo}{\begingroup
  \hypersetup{urlcolor=githubpurple}\href{https://github.com/Giu989/Critical-Points-on-the-MoR}{\faGithub}\endgroup}

\crefname{conjecture}{conjecture}{conjectures}
\Crefname{conjecture}{Conjecture}{Conjectures}

\newcommand{\G}{\mathcal{G}}
\newcommand{\F}{\mathcal{F}}
\newcommand{\bs}[1]{\boldsymbol{#1}}

\ExplSyntaxOn
\NewDocumentCommand{\tablevector}{m m m}
  {
    \seq_set_from_clist:Nn \l_tmpa_seq {#3}
    ( \eqmakebox[#1-\arabic{table}-first][r]{$#2$}
      \seq_map_indexed_inline:Nn \l_tmpa_seq
        {
          \int_compare:nNnTF {##1} = {1} {;\,} {,}
          \eqmakebox[#1-\arabic{table}-rest][r]{$##2$}
        }
    )
  }
\ExplSyntaxOff
\newcommand{\scalingvector}[2]{\tablevector{scaling}{#1}{#2}}
\newcommand{\coefficientvector}[2]{\tablevector{coefficient}{#1}{#2}}

\theoremstyle{plain}
\newtheorem{proposition}{Proposition}
\newtheorem{corollary}{Corollary}

\newtheorem{conjecture}{Conjecture}

\title{Some Critical Points on the Method of Regions}

\author[a]{Kata Benedek,}
\author[a]{Giulio Crisanti,}
\author[a]{Franz Herzog,}
\author[b]{Sven F. Stawinski}
\author[a]{and Emese Ungar}
\affiliation[a]{Higgs Centre for Theoretical Physics, School of Physics and Astronomy,\\
The University of Edinburgh, Edinburgh EH9 3FD, Scotland, UK}
\affiliation[b]{Max Planck Institute for Mathematics in the Sciences, Leipzig, Germany}

\renewcommand{\afterAffiliationSpace}{\vskip12pt}

\emailAdd{Kata.Benedek@ed.ac.uk}
\emailAdd{g.crisanti@ed.ac.uk}
\emailAdd{fherzog@ed.ac.uk}
\emailAdd{sven.stawinski@mis.mpg.de}
\emailAdd{e.ungar@sms.ed.ac.uk}

\abstract{We present a new method for identifying all the regions in the asymptotic expansion of a Feynman integral directly from the asymptotic behaviour of the critical points of the Lee--Pomeransky representation. The algorithm is practical and computationally feasible. We apply the method to several non-trivial two- and three-loop examples, covering both facet and hidden regions, the latter corresponding to pinches inside the parametric integration domain. We also obtain the overall scalings of the region integrals, directly from the critical point data. In all examples tested, we reproduce all hidden regions previously found in the literature, and identify two that, to our knowledge, were previously
unknown. We provide a proof-of-concept implementation in \textsc{Mathematica} that automates the identification of both facet and hidden regions.
}

\begin{document}
\maketitle
\flushbottom

\section{Introduction}\label{sec:intro}

The success of quantum field theory in predicting natural phenomena is one of the greatest achievements of fundamental physics. Often, for example in precision physics at the LHC or for the anomalous magnetic moment of the muon~\cite{Aoyama:2020ynm,Aliberti:2025beg}, a large part of the challenge is to compute higher-order quantum corrections to sufficiently high accuracy. A prominent method which can aid in achieving this is the method of regions~\cite{Beneke:1997zp,Smirnov:1998vk,Smirnov:1999bza,Smirnov:2002pj,Jantzen:2011nz,Smirnov:2021dkb}, which allows one to construct asymptotic expansions of Feynman integrals and amplitudes around kinematic limits. Very often an expansion around a particular limit gives sufficiently accurate predictions. Examples include the large-top-mass limit~\cite{Pak:2009bx,Pak:2009dg,Harlander:2009my} or the threshold expansion~\cite{Harlander:2002wh,Anastasiou:2014vaa,Anastasiou:2015vya,Mistlberger:2018etf} for Higgs-boson production, among many others. The method of regions is also useful for determining boundary conditions for differential equations~\cite{Liu:2017jxz,Liu:2022chg,Mistlberger:2018etf}, or simply as input data for bootstrap approaches \cite{Drummond:2013nda,Hannesdottir:2024hke,He:2025vqt,Jiang:2026eno}. Moreover, it is of interest for computing the coefficients of the logarithms one wishes to resum~\cite{Gardi:2025ule}, and it is closely linked to the development of soft-collinear effective theory~\cite{Bauer:2000yr,Bauer:2001yt,Beneke:2002ph,Becher:2014oda}.

Despite its significance for quantum field theory, the method of regions still lacks a general proof. Proofs have only been constructed in special situations, such as limits of large momenta and masses in Euclidean kinematics~\cite{Chetyrkin:1982zq,Gorishnii:1983su,Gorishnii:1986gn,LlewellynSmith:1987jx,Gorishnii:1989dd,Smirnov:1990rz,Smirnov:1994tg,Smirnov:2002pj}. An attempt at a general proof was made by Jantzen~\cite{Jantzen:2011nz}, but it rests on several assumptions, such as that the set of regions is known and that the expansions in the different regions commute. In the general situation, the first problem is that we still do not have a complete, rigorously proven algorithm for finding the set of regions. In kinematic regimes where the coefficients of the Symanzik polynomials all have the same sign, such an algorithm exists: it derives the set of regions from the lower facets of the Newton polytope~\cite{Pak:2010pt,Jantzen:2012mw}, and it has been derived for polynomials with positive coefficients~\cite{Poldaru:2026qbj} (see also~\cite{Semenova:2018cwy}). It is available in several public codes~\cite{Pak:2010pt,Jantzen:2012mw,Smirnov:2013eza,Smirnov:2021rhf,Heinrich:2021dbf}, and it has been connected to a graph-theoretical understanding of the regions~\cite{Gardi:2022khw,Ma:2023hrt,Gardi:2024axt,Ma:2025emu}.

Whenever the coefficients have different signs, however, new cancellation or pinch regions may arise. These are also known as hidden regions, since they are hidden from the Newton polytope. A general, rigorous understanding of them is still being developed~\cite{Jantzen:2012mw,Gardi:2024axt,Jones:2024mfg,Ma:2025emu,Gardi:2026mcx}. There have been several ideas to go beyond the polytope approach in the parametric representation. In simple situations, the polytope approach can be extended by a linear change of variables~\cite{Jantzen:2012mw}. A Gr\"obner-basis approach was developed in~\cite{Ananthanarayan:2018tog}. More recently, Gardi~\cite{Gardi:2026mcx} introduced an algorithm that finds hidden regions by identifying scalings of cancelling terms in the Landau equations~\cite{Landau:1959fi,Bjorken:1959fd,Nakanishi:1959jzx,Coleman:1965xm,Collins:2020euz}.

In this paper we propose an alternative algorithm based on the critical points of the Lee--Pomeransky representation. Critical points were introduced into the analysis of Feynman integrals because their number gives the signed Euler characteristic, which in most situations equals the number of master integrals~\cite{Lee:2013hzt,Bitoun:2017nre,Mastrolia:2018uzb,Frellesvig:2019uqt,Matsubara-Heo:2023ylc} (for exceptions see~\cite{Duhr:2026elp,Crisanti:2026rbc}). More recently it was realised that the critical points encode solutions to the Landau equations: Landau singularities can be located as the kinematic points where critical points disappear, i.e., where the (signed) Euler characteristic drops~\cite{Fevola:2023kaw,Fevola:2023fzn,Telen:2024sep,Chestnov:2026mpo,Crisanti:2026cuf,McLeod:2026kaf} (for other recent approaches to Landau singularities see~\cite{Mizera:2021icv,Klausen:2021yrt,Hannesdottir:2021kpd,Helmer:2024wax,Caron-Huot:2024brh,Correia:2025wtb}). More precisely, the critical points that escape to the boundary create solutions to the Landau equations there \cite{Sturmfels:2026ypb}. Our approach connects these ideas to the method of regions.

The algorithm is practically testable and can be applied to a wide range of examples. On all examples tested, we reproduce all hidden regions previously found in the literature, as well as identify previously unknown ones. A proof-of-concept \textsc{Mathematica} implementation that automates the procedure is accessible at:
\begin{center}
\hypersetup{urlcolor=githubpurple}
\url{https://github.com/Giu989/Critical-Points-on-the-MoR},
\end{center}
or through the hyperlink \githubrepo{}.

The paper is structured as follows. In \cref{sec:setup} we introduce our notation and provide a review of critical points and the method of regions. In \cref{sec:result}, after a discussion of critical point asymptotics, we provide a precise dictionary between critical points and regions. We also identify a class of critical points which are technically hidden from the polytope, but do not lead to hidden regions due to them not appearing on the first sheet. We denote these as pseudo-hidden. It is crucial for our algorithm to identify and discard such regions. This is discussed in \cref{sec:alpha_pos}.  
In \cref{sec:hiddenscalings} we classify hidden regions into three types: simple, nested and degenerate. For simple and nested regions we provide explicit formulae to read off the leading exponent of a region directly from the critical point data. In \cref{sec:examples} we show how these methods can be applied to multiple examples. We conclude in \cref{sec:conclusions}.

\section{Setup}\label{sec:setup}

We consider an $L$-loop Feynman integral with $N$ propagators,
\begin{equation}\label{eq:FI}
I(\boldsymbol s)=\int\prod_{l=1}^{L}\frac{d^dk_l}{i\pi^{d/2}}\,\prod_{i=1}^{N}\frac{1}{D_i^{\,\nu_i}}\,,\qquad D_i=-q_i^2+m_i^2-i0\,,
\end{equation}
where $d=4-2\varepsilon$, the $q_i$ are linear combinations of the loop and external momenta, and $\boldsymbol s=(s_1,\dots,s_r)$ collects the
kinematic invariants and masses. In the Lee--Pomeransky representation~\cite{Lee:2013hzt}
\begin{equation}\label{eq:LP}
I(\boldsymbol s)=c_{\boldsymbol\nu,d}\int_{\mathbb R^N_{>0}}\frac{d\boldsymbol x}{\boldsymbol x}\;
\boldsymbol x^{\boldsymbol\nu}\,\mathcal G(\boldsymbol x,\boldsymbol s)^{-d/2}\,,\qquad
c_{\boldsymbol\nu,d}=\frac{\Gamma(d/2)}{\Gamma\big(\frac{(L+1)d}{2}-|\boldsymbol\nu|\big)\prod_i\Gamma(\nu_i)}\,,
\end{equation}
with $\boldsymbol x=(x_1,\dots,x_N)$, $d\boldsymbol x/\boldsymbol x=\prod_i dx_i/x_i$,
$\boldsymbol x^{\boldsymbol\nu}=\prod_i x_i^{\nu_i}$ and $|\boldsymbol\nu|=\sum_i\nu_i$.
The Lee--Pomeransky polynomial $\mathcal G(\boldsymbol x,\boldsymbol s)$ is the sum of the first and second Symanzik polynomials $\G = \mathcal{U} + \mathcal{F}$, where $\mathcal{U}$ and $\mathcal{F}$ are homogeneous polynomials of degrees $L$ and $L+1$, respectively. We view $\G$ as a polynomial in $\boldsymbol x$ whose
coefficients are polynomials in~$\boldsymbol s$. We keep the $\nu_i$ and $d$ generic. This regulates all divergences,
including those of the region integrals introduced below.

\subsection{Euler characteristic and critical points}
It is possible to associate an Euler characteristic
$\chi(\boldsymbol{X}_s)$ to any integral of the form of \cref{eq:LP}, where $\boldsymbol{X}_s$ is the space on which the integrand is defined:
\begin{equation}
    \boldsymbol{X}_s = \mathbb{C}^{N} \setminus V(x_1\cdots x_N \,\G(x_1\boldsymbol{s})) \,.
\end{equation}
Here $V(F)$ denotes the \textit{vanishing set} of $F$, namely the set of points that satisfy $F=0$. For spaces of this kind, $\chi(\boldsymbol{X}_s)$ can be computed systematically using the critical point equations \cite{kapranovCritPts,Huh:2012,Lee:2013hzt} 
\begin{equation}\label{eq:chi1}
    \Phi = \log\bigl(\boldsymbol{x}^{\boldsymbol{\nu}}\mathcal{G}^{-d/2}(\boldsymbol{x},\boldsymbol{s})\bigr)\,, \qquad
    \chi(\bs{X}_s) =(-1)^N \times\left(\# \text{ of solutions to } \omega = \mathrm{d}\Phi = 0\right)\,,
\end{equation}
where $\bs{\nu}$ and $d$ are taken to be generic complex parameters. Indeed, with this assumption satisfied, the solutions to \cref{eq:chi1} can be shown to always be zero dimensional \cite{kapranovCritPts,Huh:2012}. As such, they are often called \textit{critical points}. 

It is useful to recast \cref{eq:chi1} as a set of polynomial equations. One can show straightforwardly that $\omega = 0$ is equivalent to the system of equations given by 
\begin{equation}\label{eq:crit_points_eqs}
    \frac{d}{2} \, \bs{x} \frac{\partial \G}{\partial \bs{x}} = \bs\nu\, \G\,, \qquad 1-x_0\, \G = 0\,,
\end{equation}
where the first equation is understood component-wise, i.e.,  $(\bs{x} \frac{\partial \G}{\partial \bs{x}})_i=x_i \frac{\partial \G}{\partial x_i}$. 
This system has $N+1$ equations and $N+1$ unknowns. The new variable $x_0$ is introduced to disallow $\G = 0$, appearing in the denominator of $\omega$. Note that this also already disallows $x_i=0$ for all $i$ since the $\nu_i$ are generic. The computation of $\chi(\bs{X}_s)$ can thus be reduced to counting the solutions (critical points) of \cref{eq:crit_points_eqs}. For brevity, we will often call the solutions of \cref{eq:crit_points_eqs} ``the critical points of $\G$''.

The Euler characteristic $\chi(\bs{X}_s)$ has an important physical interpretation: $(-1)^N \chi(\bs{X}_s)$ computes the number of \textit{master integrals} for $\bs{I}(\bs{s})$ (up to symmetries) \cite{Lee:2013hzt,frellesvig_decomposition_2019}. This connection makes the study of critical points a powerful way to probe the mathematical structures of Feynman integrals. For example, critical points have seen much success in the understanding and computation of Landau singularities \cite{Fevola:2023fzn,Chestnov:2026mpo,Sturmfels:2026ypb}, differential equations \cite{Brunello:2026vij,Mizera:2019vvs}, as well as several other related problems \cite{Mastrolia:2018uzb,Frellesvig:2019uqt,Crisanti:2026cuf,Duhr:2026elp}. As we will show below, their sensitivity to Landau singularities connects critical points directly to the method of regions.

\begin{figure}[htbp]
  \centering
  \includegraphics[width=0.3\textwidth]{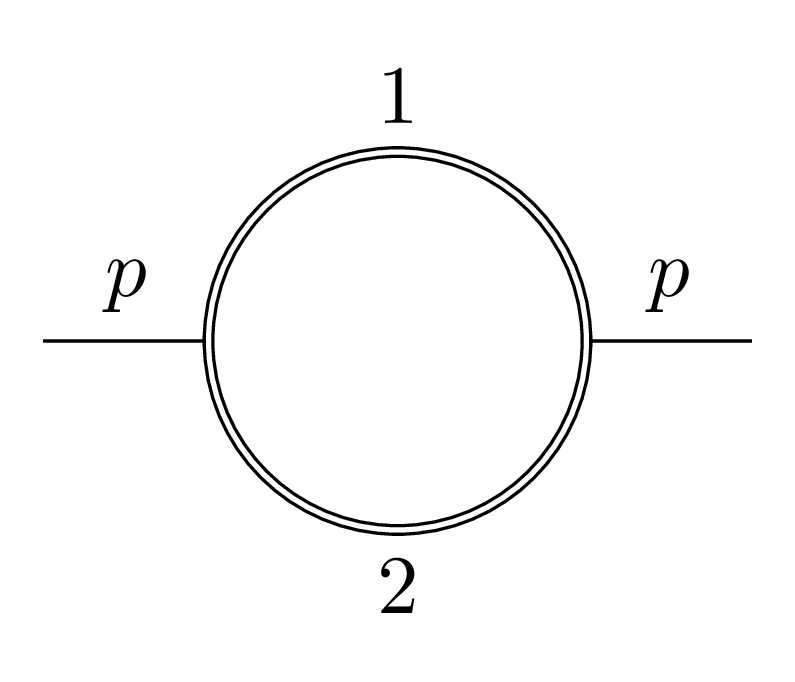}
  \caption{The one-loop massive bubble.}
  \label{fig:Bubble}
\end{figure}

\paragraph{Example.} Consider the one-loop massive bubble shown in \cref{fig:Bubble}, with generic propagator powers $\bs{\nu}=(\nu_1,\nu_2)$ in $d$ dimensions.

Its Lee--Pomeransky polynomial is 
 \begin{equation}\label{eq:Bubble_G}
 \begin{aligned}
   \mathcal{G}(\bs{x},\bs{s}) = x_1 + x_2 + m_1^2x_1^2 + m_2^2x_2^2 
     + (m_1^2+m_2^2-p^2)\,x_1x_2 \,.
 \end{aligned}
 \end{equation}
The critical point equations, \cref{eq:crit_points_eqs}, become
\begin{equation} \label{eq:Bub_genereic_CPequs}
\begin{aligned}
\frac{d}{2} \, x_1 \, \partial_1 \G= \tfrac{d}{2}\,x_1\big(1 + 2m_1^2x_1 + (m_1^2+m_2^2-p^2)\,x_2\big) &= \nu_1\,\mathcal{G}\,,\\
\frac{d}{2} \, x_2 \, \partial_2 \G=  \tfrac{d}{2}\,x_2\big(1 + 2m_2^2x_2 + (m_1^2+m_2^2-p^2)\,x_1\big) &= \nu_2\,\mathcal{G}\,,\\
  1 - x_0\,\mathcal{G} &= 0\,,
\end{aligned}
\end{equation}
where $\partial_i \G \equiv \partial \G / \partial x_i$.
 For generic $\bs{\nu}$, $d$ and kinematics this system has three solutions so that $(-1)^N\chi(\bs{X}_s) = 3$, which matches the three master integrals of the family: the bubble and the two tadpoles.

For example, at $m_1=1$, $m_2=3$, $p^2=1$, with $\bs{\nu}=(1,3)$ and $d=3$,
the system in~\cref{eq:Bub_genereic_CPequs} has the three solutions
\begin{equation}\label{eq:bub_cps_generic}
\begin{aligned}
  x_0^* &= -\frac{3}{5} , &
  \bs{x}^* &= \left( \frac{5}{3} ,\; -\frac{5}{9} \right) ,\\
  x_0^* &= \frac{4}{3}\left(25 \mp 2\sqrt{145}\right) , &
  \bs{x}^* &= -\left( \frac{5 \pm \sqrt{145}}{60} ,\;
                     \frac{35 \pm \sqrt{145}}{180} \right) \,.
\end{aligned}
\end{equation}

\subsection{Method of regions}\label{sec:regions}
Consider a limit in which the kinematic variables scale with powers of a small parameter $\lambda$
\begin{equation}\label{eq:limit}
\boldsymbol s\ \to\ \lambda^{\boldsymbol w}\boldsymbol s\,,\qquad
(\lambda^{\boldsymbol w}\boldsymbol s)_j=\lambda^{w_j}s_j\,,\qquad \lambda\to0\,,
\end{equation}
with a fixed weight vector $\boldsymbol w  \in\mathbb Q_{\geq 0}^r$. Under this scaling we may decompose $\G$ as follows:
\begin{equation}
\label{eq:hardsplit}
\mathcal G(\boldsymbol x,\lambda^{\boldsymbol w}\boldsymbol s)=\mathcal G_0(\boldsymbol x,\boldsymbol s)+\underbrace{\lambda \G_1(\boldsymbol x,\boldsymbol s) +\lambda^2 \G_2 (\boldsymbol x,\boldsymbol s)+\cdots}_{=\mathcal{G}_\lambda(\boldsymbol x,\boldsymbol s;\lambda)}\,.
\end{equation}
Here $\mathcal G_0$ is the limit $\lambda\to0$. In general we cannot simply expand the integrand and then integrate term by term. This is because there are subsets of the integration domain where this series expansion has zero radius of convergence. This happens precisely at the points where $\G_0$ vanishes, which can furthermore not be evaded by contour deformation. Thus the validity of the expansion is spoiled in neighbourhoods of solutions to the Landau equations.

The idea of the method of regions (MoR)~\cite{Beneke:1997zp,Smirnov:2002pj,Jantzen:2011nz} is to supplement the naive expansion of the integrand by further expansions in the dangerous regions:
\begin{equation}\label{eq:MoR}
I(\lambda^{\boldsymbol w}\boldsymbol s)=\sum_{R}\lambda^{e_R} I_R(\boldsymbol{s},\lambda) \,,
\qquad
\text{with}
\qquad
I_R(\boldsymbol{s},\lambda)=\sum_{k=0}^{\infty}\lambda^{k}\,I_R^{(k)}(\boldsymbol s)\,.
\end{equation}
More precisely, a (non-trivial) \emph{region}, $R$, is defined through a $\lambda$-dependent transformation $\boldsymbol x=\boldsymbol y(\boldsymbol{x}',\lambda)$ such that $\boldsymbol y(\boldsymbol{x}',0)$ is a solution to the Landau equations. The associated \emph{region integral}, $I_R$, is then defined as the integral over the series expansion of the integrand around $\lambda\to 0$ with leading exponent $e_R$:
\begin{equation}\label{eq:I_R_series}
I_R^{(k)}(\boldsymbol s)=c_{\boldsymbol\nu,d}\int_{\mathbb R^N_{>0}}
d\boldsymbol x'\; 
\frac{1}{k!}\frac{d^k}{d\lambda^k} \Big(
\lambda^{-e_R}
\Big|\det \frac{d \boldsymbol{y}}{d\boldsymbol{x'}} \Big|\,
\boldsymbol y^{\boldsymbol\nu-1}\,\mathcal G(\boldsymbol y,\lambda^{\boldsymbol w}\boldsymbol s)^{-d/2}\Big)  \Bigg|_{\lambda \to 0} \,, 
\qquad \boldsymbol{y}=\boldsymbol{y}(\boldsymbol{x'},\lambda)\,.
\end{equation}
The MoR conjecture is then that we recover the correct expansion of the original integral if we sum over all \emph{inequivalent} and \emph{scaleful} regions, of which there should be only finitely many. Here, scaleful means that the region integral, $I_R$, should not be scaleless (in which case it would just vanish). How to identify the appropriate set of regions, $R$, that make up the sum in \cref{eq:MoR} is a major open problem which we will address in this paper. In the following we will often drop the prime notation and write the new coordinates $\boldsymbol{x}'$ as $\boldsymbol{x}$.

In the \emph{hard region}, $\boldsymbol{y}(\boldsymbol{x},\lambda)=\boldsymbol x$, so $\mathcal G(\boldsymbol{y},\lambda^{\boldsymbol w}\boldsymbol s)\to\mathcal G_0(\boldsymbol x,\boldsymbol s)$ as $\lambda \to 0$. This corresponds to the naive expansion of the integrand.
In every other region, to end up with something non-trivial we therefore require that the leading term as $\lambda \to 0$ is no longer given by $\G_0$:
\begin{equation}\label{eq:balance}
\mathcal G_0(\boldsymbol y(\boldsymbol{x},\lambda)) \lesssim \lambda^{n},\qquad \mathcal{G}_\lambda(\boldsymbol y(\boldsymbol{x}, \lambda))\sim\lambda^{n}\,,
\end{equation}
for some rational number $n$.
Regions can be divided into two kinds:

\emph{(a) Endpoint or facet regions.}
These are the regions which can be fully determined by the Newton polytope method~\cite{Pak:2010pt,Jantzen:2012mw}. They correspond to pure scalings 
$\boldsymbol y(\boldsymbol{x},\lambda)=\lambda^{\boldsymbol u_R}\boldsymbol x$. By applying this rescaling we can define
\begin{equation}\label{eq:face}
\mathcal G(\lambda^{\boldsymbol u_R}\boldsymbol x,\lambda^{\boldsymbol w}\boldsymbol s)
=\lambda^{p_R}\big[\mathcal G_R(\boldsymbol x,\boldsymbol s)+\mathcal O(\lambda)\big]\,, \quad p_R = \min_{\lambda^{m_0} \bs{x^m} \in \G(\bs x, \lambda^{\boldsymbol w}\boldsymbol s)} \bigg[m_0+\bs u_R \cdot \bs m\bigg]\,,
\end{equation}
where the new leading polynomial, $\mathcal G_R$, collects the terms with the lowest power of $\lambda$. 
The region integral is
then obtained by expanding around $\mathcal G_R$, and has leading exponent
$e_R=\boldsymbol u_R\cdot\boldsymbol\nu-\frac d2\,p_R$. The Newton polytope can be thought of as enumerating all possible transformations of the type $\boldsymbol y(\boldsymbol{x},\lambda)=\lambda^{\boldsymbol u_R}\boldsymbol x$ that produce a scaleful region integral. Note that the hard region is the trivial facet region given by $\bs u_R = \bs 0$.

If all coefficients of $\mathcal G$ have the same sign, it can be shown that all regions are of endpoint type: intuitively, if every coefficient is positive, then there cannot be cancellations between monomials (in the positive orthant) when solving the Landau equations. This rules out complicated forms of $S_R$ (corresponding to pinch-type solutions in the bulk) which would have to be approached with more complicated transformations discussed below.

\emph{(b) Pinch or (pseudo-)hidden regions.}
A pinch/(pseudo-)hidden region is any region which is not a pure scaling, and thus cannot be obtained from the Newton polytope method. There is currently no precise mathematical criterion for when they appear. One of the main points of this paper is to propose such a criterion using the critical points, see \cref{sec:result}. 

A general region can be parametrised as
\begin{equation}
\label{eq:pinchgen}
\boldsymbol y(\boldsymbol{x},\lambda)=\lambda^{\boldsymbol u_R}\big(\boldsymbol\sigma(\boldsymbol{x})+\boldsymbol\eta(\boldsymbol{x},\lambda)\big)\,,\qquad
\boldsymbol\sigma(\boldsymbol{x})\in S_R\,\, \forall\, \,\boldsymbol{x}\,,\quad \text{and} \quad \boldsymbol\eta(\boldsymbol{x},\lambda)\Big|_{\lambda\to0}\to\boldsymbol 0\ \,,
\end{equation}
where $S_R$ is the Landau singular surface
\begin{equation}\label{eq:SR}
S_R=\big\{\boldsymbol p \in (\mathbb{C}^*)^N : \ \mathcal G_R(\boldsymbol p)=\partial_i\mathcal G_R(\boldsymbol p)=0\big\}\,,
\end{equation}
and $\mathcal G_R$, as in \cref{eq:face}, is the leading term of $\G(\boldsymbol x \lambda^{\boldsymbol{u}_R},\boldsymbol{s}\lambda^{\boldsymbol{w}})$ in $\lambda$. So in words: as $\lambda\to 0$, $\boldsymbol y(\boldsymbol{x},\lambda)$ approaches, after the endpoint scaling $\boldsymbol u_R$, a point $\boldsymbol\sigma$ on the singular surface $S_R$.
Note that by restricting the solutions to $(\mathbb{C}^*)^N$ we still cover the entire physical domain $\mathbb{R}^N_{>0}$, while at the same time avoiding trivial vanishing solutions. Note that the term ``pinch'' refers to the fact that at least in some coordinates the associated Landau singularity leads to a contour getting pinched. 
 
It is important to note that, unlike facet regions, not all pinch solutions will contribute to the MoR expansion. This is because the singular set $S_R$ may or may not intersect the physical (first sheet) integration domain $\mathbb{R}^N_{>0}$, of the region integral. If $S_R \cap\mathbb{R}^N_{>0} = \emptyset$, then no singular behaviour occurs in the positive orthant, and thus the physical contour is not actually pinched and so cannot contribute to the MoR expansion. We denote such solutions as \textit{pseudo-hidden} regions. Conversely, if $S_R \cap\mathbb{R}^N_{>0} \neq \emptyset$ then such a region may contribute to the MoR as a \textit{hidden} region.

Whether a pinch is hidden or pseudo-hidden depends on both the chosen kinematics and the sheet of $\bs I(\bs s)$ one expands on (usually the first but in principle any could be chosen). This distinction is very similar to the distinction between threshold and pseudo-threshold Landau singularities. A more detailed discussion can be found in \cref{sec:alpha_pos}.

It is useful to choose a parametrisation, which splits the integration variables into a set of intrinsic coordinates, $\rho_i$, which parametrise the singular surface $S_R\cap\mathbb R^N_{>0}$, and a set of $c_R$ (the codimension of $S_R$) normal coordinates $\zeta_j$, which parametrise directions orthogonal to $S_R$, in analogy with the momentum-space treatment of pinch surfaces \cite{Sterman:1978} (see also \cite[Ch.~5.7]{Collins:book}). The region is then parametrised by rescaling $\zeta_j= \lambda^{v_{R,j}}\hat\zeta_j$. Thus, we can write
\begin{equation}
\boldsymbol{\sigma}(\boldsymbol{x})=\boldsymbol{\sigma}(\boldsymbol{\rho})\,,\qquad 
\boldsymbol{\eta}(\boldsymbol{x},\lambda)=\boldsymbol{\eta}(\boldsymbol{\rho},\lambda^{\boldsymbol{v}_R}\hat{\boldsymbol{\zeta}})    
\end{equation}
with slight abuse of notation, as $\boldsymbol{\sigma}(\boldsymbol{x})$ is a function of $\bs \rho$ as it is of $\bs x$. Since, by definition $\G_R(\boldsymbol{\sigma}(\boldsymbol{x}),\boldsymbol{s})=0$, in the limit $\lambda\to0$ there exists a cancellation of several monomials in $\G_R$, and we write the leading behaviour as 
\begin{equation}\label{eq:pinchlead}
\mathcal G\big(\boldsymbol y(\bs x,\lambda),\lambda^{\boldsymbol w}\boldsymbol s\big)\Big|_{\lambda\to0}\simeq\lambda^{h_R}\,
P_R(\boldsymbol\rho,\hat{\boldsymbol\zeta})\,,
\end{equation}
with $P_R$ the leading polynomial of the region. Two effects add up to $h_R$: the endpoint scaling $p_R$ given by $\boldsymbol u_R$, and the cancellation inside $\mathcal G_R$ near $S_R$, whose strength is set by how
$\boldsymbol\eta$ vanishes with $\lambda$. 
The overall  scaling of the region is determined by combining the final scalings of the integration measure  from both $\boldsymbol{u}_R$ and $\boldsymbol{v}_R$ with the scaling of $\G$ given in (\ref{eq:pinchlead}). 
For a single such pinch surface the leading exponent is then
\begin{equation}\label{eq:eRgen}
e_R=\boldsymbol u_R\cdot\boldsymbol\nu-\tfrac d2\,h_R+\textstyle\sum_{j=1}^{c_R}v_{R,j}\,,
\end{equation}
where the last term is the power of $\lambda$ in the normal measure, $d^{c_R}\boldsymbol\zeta\propto
\lambda^{\sum_jv_{R,j}}d^{c_R}\hat{\boldsymbol\zeta}$. There could in general be nested pinch surfaces, in which case one needs to sum over the combined scalings of normal coordinates for each nested surface. This will be discussed in more detail in  \cref{sec:hiddenscalings}, where we also provide recipes for extracting the $e_R$ directly from critical point data.  

\subsection{Examples}\label{sec:bubble_examples}

Let us return to the bubble, \cref{fig:Bubble}, of \cref{eq:Bubble_G}, and take $\bs{\nu}=(1,1)$, $|\bs{\nu}| = 2$, in $d=4-2\varepsilon$.
We consider the small-mass (SM), threshold (T) and pseudo-threshold (PT) limits of the bubble in turn.

\paragraph{Small-mass expansion.}
The first limit is the small-mass expansion in the mass of edge 1, $m_1^2 \to \lambda\, m_1^2$ with $\lambda \to 0$, such that $\bs{w} = (0,1,0)$ for $\bs{s} = (p^2, m_1^2, m_2^2)$.
In these kinematics we have
\begin{equation}
\begin{aligned}
    \mathcal{G}(\bs{x}, \lambda^{\bs{w}}\bs{s})_{\rm SM}
     ={} \underbrace{x_1 + x_2  + x_2^2\, m_2^2 + x_1 x_2\, (m_2^2-p^2)}_{\G_0}
       + \underbrace{\lambda \big( x_1^2\, m_1^2 + x_1 x_2\, m_1^2 \big)}_{\G_{\lambda}} \, . \label{eq:bub_m1_G}
\end{aligned}
\end{equation}
For $p^2<m_2^2$, all coefficients of $\G_{\rm SM}$ in \cref{eq:bub_m1_G} are positive, so no cancellation between monomials can occur in $\mathbb{R}^2_{>0}$, and all regions are facet regions. By constructing the Newton polytope of \cref{eq:bub_m1_G}, we find two regions: the hard region, with $\bs{u}_h = (0,0)$, and a soft region, with scaling vector $\bs{u}_s = (-1,0)$. We can now carry out the change of variables $\bs{x} = \bs{y}(\bs{x}', \lambda)$, such that $\G(\bs{x}, \lambda^{\bs{w}} \bs{s}) \to \G(\bs{y}(\bs{x}', \lambda), \lambda^{\bs{w}} \bs{s})$, in each region. After dropping the primes ($\bs x'\to \bs x$), we have 
\begin{equation}\label{eq:Example_bub_G_hard_soft}
\begin{aligned}
\mathcal{G}^{(h)}_{\rm SM} ={}& \lambda^0 \big( x_1 + x_2 + x_2^2\, m_2^2 + x_1 x_2\,( m_2^2 -p^2)\big) + \lambda \big( x_1^2\, m_1^2 + x_1 x_2\, m_1^2 \big) , \\
\mathcal{G}^{(s)}_{\rm SM} ={}& \lambda^{-1} \big( x_1 + x_1^2\, m_1^2 + x_1 x_2\, (m_2^2-p^2) \big) + \lambda^0 \big( x_2 + x_1 x_2\, m_1^2 + x_2^2\, m_2^2 \big) .
\end{aligned}
\end{equation}
We can thus read off $p_h = 0$, as expected, from which we conclude the overall region scaling $e_h = 0$. In the soft region, \cref{eq:Example_bub_G_hard_soft} gives $p_s = -1$. Since $\bs{\nu} = (1,1)$, the regulator factor is unity, $\bs{y}^{\bs{\nu}-1} = 1$.
The measure contributes $\lambda^{-1}$ and $\G^{-d/2}$ contributes $\lambda^{d/2}$, giving $e_s = d/2 - 1 = 1 - \varepsilon$.
The MoR then gives 
 \begin{equation}
   I(\lambda^{\bs{w}}\bs{s})_{\rm SM}
   = \lambda^{0}\, I_h(\bs{s},\lambda)_{\rm SM} + \lambda^{1-\varepsilon}\, I_s(\bs{s},\lambda)_{\rm SM} \,,
   \label{eq:bub_regions}
 \end{equation}
with
 \begin{align*}
   \frac{I_h(\bs{s},\lambda)_{\rm SM}}{c_{(1,1),d}}
  &= \int_{\mathbb{R}^2_{>0}} \mathrm{d}\bs{x}\; 
  T_\lambda( {\mathcal{G}^{(h)}_{\rm SM}}^{-d/2})\,,
  &\quad 
  \frac{I_s(\bs{s},\lambda)_{\rm SM}}{c_{(1,1),d}}
  &=  \int_{\mathbb{R}^2_{>0}} \mathrm{d}\bs{x}\; 
  T_\lambda( {\mathcal{G}^{(s)}_{\rm SM}}^{-d/2}\lambda^{-1-e_s})  \,,
 \end{align*}
   where $T_\lambda$ denotes the (all-order) Taylor expansion around $\lambda\to0$ 
   and  
 \begin{equation}
   c_{(1,1),d} = \frac{\Gamma(2-\varepsilon)}{\Gamma(2-2\varepsilon)} \, .
 \end{equation}

\paragraph{Threshold expansion.}
For the threshold expansion we define $\tau \equiv p^2 - (m_1 + m_2)^2$ with $\tau > 0$. The threshold then lies at $\tau = 0$, and the expansion is the limit $\tau \to \lambda \tau$, $\lambda \to 0$, i.e., $\bs{s} = (\tau, m_1^2, m_2^2)$ and $\bs{w} = (1,0,0)$.
Writing $\delta = m_1 x_1 - m_2 x_2$, the Lee--Pomeransky polynomial is then given by
\begin{equation}\label{eq:Bub_TH_G}
    \mathcal{G}(\bs{x}, \lambda^{\bs{w}}\bs{s})_{\rm T} = \underbrace{x_1 + x_2 + \delta^2}_{\G_0} \underbrace{{}-\lambda \tau\, x_1 x_2}_{\G_{\lambda}} \, .
\end{equation}
The Newton polytope of \cref{eq:Bub_TH_G} has only the hard region, $\bs{u}_h = (0,0)$. 
Unlike in the small-mass expansion, $\G_0$ contains the negative monomial $-2m_1m_2\,x_1x_2$, so the argument above does not exclude hidden regions, and indeed there is a pinch.

Rescaling $\bs{x} \to \lambda^{\bs{u}_{\rm hidd}}\bs{x}$ with $\bs{u}_{\rm hidd} = (-1,-1)$, the term $\delta^2$ is of
order $\lambda^{-2}$, while $x_1 + x_2$ and $\lambda\tau x_1 x_2$ are of order
$\lambda^{-1}$. A pinch arises near the line $\delta = 0$, where $\delta^2$ is suppressed to order $\lambda^{-1}$, the same order as $x_1 + x_2$ and $\lambda\tau x_1 x_2$, i.e., for $\delta \sim \lambda^{-1/2}$, a factor $\lambda^{1/2}$ below its generic size $\lambda^{-1}$. The leading polynomial and its Landau singular surface, \cref{eq:SR}, are
\begin{equation}
  \G_{\rm hidd} = (m_1x_1 - m_2x_2)^2 , \qquad
  S_{\rm hidd} = \{\bs{x}\in(\mathbb{C}^*)^2 : m_1x_1 = m_2x_2\} ,
\end{equation}
where the label anticipates the result shown below: the pinch is a hidden region (hidd).
For $m_1, m_2 > 0$, $S_{\rm hidd}$ intersects $\mathbb{R}^2_{>0}$ along the ray
$x_2 = m_1x_1/m_2$, $x_1 > 0$, so the threshold pinch is indeed a \textit{hidden region}. In the hidden region, $\G \sim \lambda^{-1}$, so $h_{\rm hidd}=-1$. The single normal direction is suppressed by $\lambda^{1/2}$, so $v_{\rm hidd}=1/2$. \Cref{eq:eRgen} then gives
\begin{equation}
    e_{\rm hidd}=\bs{u}_{\rm hidd}\cdot\bs{\nu}-\tfrac d2\,h_{\rm hidd}+v_{\rm hidd} = -2 + (2-\varepsilon) + \frac{1}{2} = \frac{1}{2}-\varepsilon\,,
\end{equation}
the familiar $\tau^{1/2-\varepsilon}$ behaviour at threshold. The complete expansion is therefore
\begin{equation}\label{eq:bub_regions_T}
   I(\lambda^{\bs{w}}\bs{s})_{\rm T}
  = \lambda^{0}\, I_h(\bs{s},\lambda)_{\rm T} + \lambda^{1/2-\varepsilon}\, I_{\rm hidd}(\bs s, \lambda)_{\rm T} \,.
\end{equation}

\paragraph{Pseudo-threshold expansion.}
For the pseudo-threshold expansion we instead define $\tau \equiv p^2 - (m_1 - m_2)^2$ with $\tau > 0$, and again take $\tau \to \lambda \tau$, with $\bs{s} = (\tau, m_1^2, m_2^2)$ and $\bs{w} = (1,0,0)$. The Lee--Pomeransky polynomial is
\begin{equation}\label{eq:Bub_PTH_G}
    \mathcal{G}(\bs{x}, \lambda^{\bs{w}}\bs{s})_{\rm PT} = \underbrace{x_1 + x_2 + (m_1x_1 + m_2x_2)^2}_{\G_0} \underbrace{{}-\lambda \tau\, x_1 x_2}_{\G_{\lambda}} \, ,
\end{equation}
which is \cref{eq:Bub_TH_G} with $m_2 \to -m_2$. As at threshold, the Newton polytope has only the hard region.
Now all coefficients of $\G_0$ are positive, but $\G_\lambda = -\lambda\tau x_1x_2$ is negative for $\tau>0$, so the positivity argument does not apply either. The same rescaling, with $\bs{u}_{\rm phidd} = (-1,-1)$, again gives a pinch, now near the line $m_1x_1 + m_2x_2 = 0$, with
\begin{equation}
  \G_{\rm phidd} = (m_1x_1 + m_2x_2)^2 , \qquad
  S_{\rm phidd} = \{\bs{x}\in(\mathbb{C}^*)^2 : m_1x_1 = -m_2x_2\} ,
\end{equation}
where the label anticipates that this pinch is pseudo-hidden (phidd).
Indeed, $S_{\rm phidd}$ does not intersect $\mathbb{R}^2_{>0}$. Although $\G$ itself contains the negative monomial $-\lambda\tau x_1x_2$, this term is subleading after the rescaling, and $\G_{\rm phidd}$ has only positive coefficients, so it cannot vanish on $\mathbb{R}^2_{>0}$. The pseudo-threshold pinch is therefore a \textit{pseudo-hidden region} and does not contribute, so that
\begin{equation}\label{eq:bub_regions_PT}
  I(\lambda^{\bs{w}}\bs{s})_{\rm PT} = \lambda^{0}\, I_h(\bs{s},\lambda)_{\rm PT} \,.
\end{equation}
In \cref{sec:crit_points_and_MOR,sec:bubble_example_sec3,sec:hiddenscalings} we show how $\bs{u}_{\rm hidd}$, $h_{\rm hidd}$ and $e_{\rm hidd}$ follow directly from the critical points.

\section{Critical Points as  Region Identifiers}\label{sec:result}
In this section we will turn to our main proposal: we can identify regions based on the behaviour of the critical points in the kinematic limit in question. Before going into the technical details let us briefly summarise why this could be a natural identification. First of all it is known that the critical points that escape in the kinematic limit precisely tend towards solutions to the Landau equations \cite{Sturmfels:2026ypb}. They hence ``zoom in'' on Landau solutions just as regions should. Secondly, the number of master integrals is directly tied to the number of critical points \cite{Lee:2013hzt}. Hence one can expect to find scaleful region integrals if one bases their choice on where the critical points escape to. We thus see that the properties of critical points are naturally related to the defining properties of a region, providing good motivation for our proposal. In the rest of this section we will make this proposal more precise.

\subsection{Critical point asymptotics}\label{sec:crit_point_asymptotics}
We now turn to studying the behaviour of the solutions to \cref{eq:crit_points_eqs} in the limit $\lambda \to 0$. To this end, let $\bs{x}^*(\lambda)$ be a critical point that solves \cref{eq:crit_points_eqs}, where we emphasise that its location in $\bs{x}$-space depends on the value of the kinematic parameter $\lambda$. In the limit $\lambda \to 0$, each critical point will admit a Puiseux (fractional power series) expansion
\begin{equation}\label{eq:puiseux}
\bs x^*=\lambda^{\bs a}\big(\bs \sigma^*+\mathcal{O}(\lambda^{1/n})\big)\,,\qquad
x_0^*=\lambda^{a_0}\big(\sigma_0^*+\mathcal{O}(\lambda^{1/n})\big)\,, \qquad \G^* = \G(\bs x^*,\lambda^{\bs w}\bs s) = \frac{1}{x_0^*}\,.
\end{equation}
The third equation follows from $1-x_0\G=0$, as $x_0$ is the inverse of $\G$. We now divide the critical points into different classes depending on their behaviour in this limit. This classification will prove crucial in \cref{sec:crit_points_and_MOR} to draw a connection between the method of regions and critical points.

As $\lambda \to 0$, a critical point can either approach a limit in the bulk of $\bs X_s$, or it can escape to a point on the boundary, namely ${\{\bs x=0\}\cup\{\bs x=\infty\}\cup\{\mathcal{G}=0\}}$. We classify this behaviour as \textit{bounded} and \textit{escaping}, respectively.

If a critical point is escaping, then $a_i < 0$ for at least one $i\in \{0,1,\dots ,N\}$ in \cref{eq:puiseux}. This can be seen as follows: if some $x^*_i \to \infty$ it is clear that $a_i < 0$.  Likewise, if $\G^* \to 0$, then $x^*_0 \to \infty$ and thus $a_0 < 0$. Finally, if $x^*_i \to 0$, then $\G^* \to 0$ from \cref{eq:crit_points_eqs} and thus once again $a_0 < 0$.

A bounded critical point 
    must have $a_0=\bs a = 0$. If $a_i > 0$ then clearly $x_i^* \to 0$ which is a boundary point. If $a_0 > 0$ then $x_0^* \to 0$ and $\G^* \to \infty$. But $\G$ is a polynomial with finite coefficients. This forces at least one $x_i^*$ to tend to infinity, so the critical point again approaches the boundary of $\bs X_s$.

This partitioning of the critical points has a direct physical interpretation: it has been shown that if $\lambda=0$ is a Landau singularity of $\bs I(\bs s)$, then $|\chi(\bs X_s)|$ must drop in value at $\lambda = 0$ \cite{Fevola:2023fzn,Helmer:2025yuf,Helmer:2025ljj,matsubaraheo2025hypergeometricdiscriminants}. Since the system in \cref{eq:crit_points_eqs} has only finitely many isolated solutions, the only way for this to occur is if at least one $\bs x^*$ approaches the boundary of $\bs X_s$ \cite{Chestnov:2026mpo}. Thus at least one critical point must be escaping if $\lambda=0$ is a Landau singularity.

Whilst the value of $a_0$ can be read off directly from \cref{eq:puiseux}, it is also possible to build an upper bound, using only the leading exponent vector $\bs a$ and the monomial powers in $\G$: 
\begin{equation}\label{eq:expected_a0}
    a_0 \leq -\min_{\lambda^{m_0} \bs{x}^{\bs m} \in \G(\bs{x},\lambda^{\bs w} \bs s)} \bigg[m_0+\bs a \cdot \bs m\bigg]\,.
\end{equation}
The RHS of \cref{eq:expected_a0} computes the scaling of $x^*_0$ obtained by inserting the leading scaling \textit{only} for each coordinate $\bs x^*$ into $\G$.

\Cref{eq:expected_a0} provides motivation to divide escaping critical points further into two subclasses, based on whether this inequality is saturated: if \cref{eq:expected_a0} is saturated, namely the RHS returns exactly $a_0$, then we say that this critical point has an \textit{expected} scaling.

If instead the bound is not saturated, then cancellations between dominant monomials of $\G$ raise the leading power of $\lambda$ in $\G^*$, so $a_0$ is smaller than the value on the RHS of \cref{eq:expected_a0}. We then say that this critical point has an \textit{unexpected} scaling.  

Finally, it is important to note that bounded critical points always have \textit{expected} scaling. Indeed if $\bs a = 0$, then the RHS of \cref{eq:expected_a0} reduces to $-\min[m_0]$. But if $\G_0 \neq 0$ then there exists at least one monomial with no $\lambda$ dependence (which will always be true for Feynman integrals where $\G = \mathcal{U}+\mathcal{F}$) and thus $\min[m_0]=0$, fully saturating the $a_0 =0$ bound.

\begin{samepage}
In summary, we can divide critical points into three classes.
\begin{itemize}
\item[(i)] \emph{Bounded, with expected scaling.} $a_0=\boldsymbol{a}=0$.
\item[(ii)] \emph{Escaping, with expected scaling.} $a_i<0$ for at least one $i\in \{0,1,\dots,N\}$ and\\
  ${a_0=-\min_{(m_0,\bs m)}(m_0+\bs a\cdot\bs m)}$.
\item[(iii)] \emph{Escaping, with unexpected scaling.} $a_i<0$ for at least one $i\in \{0,1,\dots,N\}$ and\\
  ${a_0<-\min_{(m_0,\bs m)}(m_0+\bs a\cdot\bs m)}$.
\end{itemize}
\end{samepage}

Our \textsc{Mathematica} implementation~\githubrepo{} automatically extracts the scaling exponents $(a_0;\bs a)$ in \cref{eq:puiseux} and assigns each critical point to one of the three classes above.
\subsection{Connecting critical points and region scalings}\label{sec:crit_points_and_MOR}
In \cref{sec:crit_point_asymptotics} we classified the behaviour of critical points into three distinct types. In this section, we present the central proposal of this work: the critical point classes are in one-to-one correspondence with the types of regions in the MoR. We start our discussion by considering the well-understood hard and facet regions.\\

\begin{proposition}\label{prop:asym}
    Every region scaling $\bs u_R$ of regions found by the Newton polytope method is in one-to-one correspondence with a scaling vector $\bs a=\bs u_R$ of a critical point with expected scaling. Furthermore, the class of the critical point, as defined in \cref{sec:crit_point_asymptotics}, identifies exactly the type of region:
    \begin{itemize}
        \item[(i)] If the critical point is bounded, $\bs u_R = \bs a = \bs0$ identifies the hard region.
        \item[(ii)] If the critical point is escaping with expected scaling, then $\bs u_R = \bs a$ identifies a facet/endpoint region.
    \end{itemize}
\end{proposition}

\begin{proof}
To see this suppose we have a critical point $\bs x^*$, from which we identify a candidate region vector, $\bs u_R = \bs a$. The operator $x_i\partial_{x_i}$, is invariant under the rescaling $\boldsymbol x=\lambda^{\boldsymbol u_R}\boldsymbol x'$.
Equating the coefficients of $\lambda^{p_R}$ in the critical-point equations \eqref{eq:crit_points_eqs} using the expansion in \cref{eq:face} thus gives
\begin{equation}\label{eq:critlead}
\bs\nu\,\mathcal G_R(\boldsymbol\sigma^*)=\frac{d}{2}\bs\sigma^*\, \frac{\partial \G_R}{\partial \bs x}(\bs \sigma^*)\,.
\end{equation}
For a branch with expected scaling, whether bounded or escaping, we have $p_R=-a_0$ by \cref{eq:face,eq:expected_a0}. Therefore
\begin{equation}\label{eq:expected_g_not_zero}
    \G_R(\bs \sigma^*) = \frac{1}{\sigma^*_0} \neq 0\,.
\end{equation}
Thus, \cref{eq:critlead,eq:expected_g_not_zero} show that $\bs\sigma^*$ is a \textit{critical point} of $\Phi_R=\log(\bs x^{\bs \nu}\,\G_R^{-d/2})$. This implies that the Euler characteristic associated to $\G_R$ is nonvanishing, $\chi \neq 0$, which forces $\G_R$ to \textit{not} be scaleless.\footnote
{
    An equivalent argument that does not use the Euler characteristic is as follows: 
    If the Newton polytope of $\mathcal G_R$ is not
    $N$-dimensional, $\mathcal G_R$ is quasi-homogeneous, $\sum_iv_ix_i\partial_i\mathcal G_R=q\,\mathcal G_R$ for some
    $\boldsymbol v\neq\boldsymbol 0$, and thus \cref{eq:critlead} gives
    $\big(\tfrac2d\,\boldsymbol\nu\cdot\boldsymbol v-q\big)\,\mathcal G_R(\boldsymbol\sigma^*)=0$. For generic $\boldsymbol\nu$
    this forces $\mathcal G_R(\boldsymbol\sigma^*)=0$, a contradiction.
}
Since the region Newton polytope of $\G$ identifies \textit{all possible} rescalings such that $\G_R$ is scaleful, $\bs a = \bs u_R$ must be a vector identified by the region Newton polytope. 

This argument shows that any leading exponent vector $\bs a$, stemming from a critical point with expected scaling, is contained in the scalings obtained by the polytope. The converse can be argued as follows.

Suppose the Newton polytope produces a scaling $\bs u_R \neq \bs a$. Then, since the Newton polytope always produces scaleful integrals, $\G_R$ would not be scaleless, and thus would have $\chi \neq 0$. This means that $\G_R$ must have at least one critical point associated to it. 
From the coordinate change $\bs x = \lambda^{\bs u_R} \bs x'$, we have from \cref{eq:face} that
\begin{equation}
    \G_R(\bs x',\bs s) = \lim_{\lambda \to 0} \left[\frac{\G(\lambda^{\bs u_R}\bs x', \lambda^{\bs w} \bs s)}{\lambda^{p_R}} \right]\,.
\end{equation}
By tracing the smooth paths of the critical points as $\lambda \to 0$, it follows that the critical points of $\G_R(\bs x',\bs s)$ must be limits of those of $\G(\lambda^{\bs u_R}\bs x', \lambda^{\bs w} \bs s)$ that have remained \textit{bounded} in the $\bs x'$ coordinates, so cannot have scaling in any direction: $\bs a' = 0$. Mapping back into the original $\bs x$ coordinates it is clear that $\bs a = \bs u_R+ \bs a'$ and thus that there exists a critical point with scaling $\bs a = \bs u_R$.
\end{proof}

\Cref{prop:asym} establishes that the critical points with expected scaling precisely correspond to the regions found by the Newton polytope method. In general, there are however further critical points escaping in the limit $\lambda \to 0$ with unexpected scaling. Also it is well-known that the regions found by the Newton polytope method will in general not suffice. It is hence natural to expect there to be a relation between these hidden regions and the critical points with unexpected scaling. One of the main points of our paper is to claim that this is indeed correct. \\

\begin{conjecture}
\label{def:hiddenRegion}
     The scaling vectors $\bs a$ coming from critical points with unexpected scaling are in one-to-one correspondence with pinch/(pseudo-)hidden regions with overall scaling $\bs u_R = \bs a$.
\end{conjecture}

While we cannot prove this rigorously, given the absence of a precise definition of a hidden region, we have strong confidence that it is true. In particular, in all eleven examples we have studied in detail in \cref{sec:examples}, which go up to three loops, this conjecture indeed gives the correct set of pinch regions. Note, however, that the conjecture only gives us the existence of pinch regions together with their overall scaling vectors $\bs u_R$. At the moment we do not know how to recover the concrete change of variables, i.e., the precise functions $\bs \sigma$ and $\bs \eta$, which we leave to future work. We will show in \cref{sec:hiddenscalings} that we can furthermore predict the region scalings $e_R$ from the critical points, at least in the majority of situations. We will now give some further arguments in favour of the validity of \cref{def:hiddenRegion}.

One important point to note is that, for an escaping branch with unexpected scaling, we have $p_R < -a_0$ by \cref{eq:face,eq:expected_a0}. Since $-a_0$ is the exact leading scaling of $\G$ on the critical point, any smaller possible powers must cancel, forcing
\begin{equation} \label{eq:GR_sgimastar}
    \G_R(\bs\sigma^*) =0\,.
\end{equation}
From \cref{eq:critlead} we also have that 
\begin{equation}\label{eq:crit_point_solves_landau}
    \frac{\partial\G_R}{\partial \bs x}(\boldsymbol\sigma^*)=\G_R(\bs\sigma^*) =0\,.
\end{equation}
Thus, $\bs \sigma^*$ does \textit{not} satisfy the critical point equations, but instead satisfies the \textit{Landau equations} for $\G_R$, i.e., it is a singular point of $\G_R$. In other words, we see that even after the coordinate transformation $\boldsymbol x=\lambda^{\boldsymbol u_R}\boldsymbol x'$, the behaviour of $\G_R$ is not sufficient to capture the leading behaviour of $\G$ in at least some neighbourhood (in this case of the critical point). This is a characteristic feature of a hidden region, where $-a_0 = h_R \neq p_R$. 

Another important point is that we can expect the region integrals arising from a pinch region according to \cref{def:hiddenRegion} to be scaleful. To see this we use the leading polynomial $P_R$ defined in \cref{eq:pinchlead}.
Note that $P_R$  arises from remainder terms, since $\G_R(\bs\sigma^*)=0$. 
We assume the existence of coordinates $\bs x'=(\bs \rho, \hat{\bs\zeta})$ which tend to a finite point $(\bs x'_0)^*$ at the critical point $\bs x^*$ as $\lambda\to 0$. To see that $(\bs x'_0)^*$ is indeed a critical point of the hidden region integrand $\bs \sigma^{\bs \nu} P_R^{-d/2}$ we need to show that it is a critical point of
\begin{equation}
\Phi_R^P=\bs \nu\cdot\log\bs\sigma(\bs\rho)-\tfrac d2\,\log P_R(\bs x')\,.
\end{equation}
We first note that as $\lambda\to0$
\begin{equation}
\label{eq:PHI2PHIPR}
\Phi= (\bs u_R\cdot\bs\nu-\tfrac d2 h_R)\log \lambda +\Phi^P_R(\bs x') + o(1)\,.   
\end{equation}
The critical point equations can be related to those in $\bs x'$ as follows 
\begin{equation}
\frac{\partial \Phi }{\partial x_i} \Big|_{\bs x^*} = \frac{\partial x_j'}{\partial  x_i} \frac{\partial \Phi}{\partial  x'_j}\Big|_{(\bs x')^*}  = 0 \,. 
\end{equation}
The Jacobian has full rank and thus 
\begin{equation}
\frac{\partial \Phi}{\partial  x'_j} \Big|_{(\bs x')^*} =0\, \implies \, \frac{\partial \Phi_R^P(\bs x')}{\partial  x'_j}|_{(\bs x')^*} =o(1)   \,, 
\end{equation}
where we use \cref{eq:PHI2PHIPR} in the second equation. Note that since the $o(1)$ terms in \cref{eq:PHI2PHIPR} are analytic in $\bs x'$, they remain $o(1)$ also for the derivatives.
Therefore, as $\lambda\to0$ we have
\begin{equation}
\frac{\partial \Phi_R^P(\bs x')}{\partial  x'_j}\Big|_{(\bs x'_0)^*} =0\,. 
\end{equation}
This implies that the hidden region integrand has a critical point associated to it.
For generic $\bs\nu$ and $d$ we expect that the associated region integral is therefore not scaleless.

There is an important subtlety here, namely that it is not generally clear that we can identify the critical points of the region integrals with genuine master integrals in the case of pinch regions. Indeed to study this more carefully we would need a more explicit description of the associated region transformation, i.e., of the functions $\bs{\sigma}$ and $\bs\eta$. Since we will not discuss these in this work, we will for the purpose of this paper simply assume that they can be chosen in such a way that the identification works. Under this assumption the above argument establishes that the corresponding region integrals are scaleful.

\subsection{Example}
\label{sec:bubble_example_sec3}
We now return to the bubble of \cref{fig:Bubble} and follow its three critical points through the three limits of \cref{sec:bubble_examples}. The upper sign refers to the threshold expansion and the lower sign to the pseudo-threshold expansion.
To leading order in $\lambda$ and for generic $\bs \nu$, the \textit{escaping} critical point of the small-mass expansion is
\begin{equation}\label{eq:bub_cp_SM}
  x_0^* = \frac{4(|\bs{\nu}|-d)^2\,m_1^2}{d\,(2\nu_1-d)}\,\lambda ,
  \qquad
  \bs{x}^* = \left( -\frac{2\nu_1-d}{2(|\bs{\nu}|-d)\,m_1^2\,\lambda} ,\;
                    \frac{\nu_2}{(|\bs{\nu}|-d)\,(p^2-m_2^2)} \right) ,
\end{equation}
and the escaping critical point of the (pseudo-)threshold expansion is
\begin{equation}\label{eq:bub_cp_PT}
  x_0^* = \mp\,\frac{4(|\bs{\nu}|-d)^2\,m_1m_2\,\tau}{d\,(2|\bs{\nu}|-d)\,(m_1\pm m_2)^2}\,\lambda ,
  \qquad
  \bs{x}^* = \frac{(2|\bs{\nu}|-d)\,(m_1\pm m_2)}{2(|\bs{\nu}|-d)\,\tau\,\lambda}
             \left( \frac{1}{m_1} ,\; \pm\frac{1}{m_2} \right) .
\end{equation}
In \cref{tab:bubble_cps} we present the critical points evaluated at the generic point
\begin{equation}
    m_1=2\,, \quad m_2=1\,, \quad p^2=\frac{1}{2}\, , \quad \tau=1\,, \quad \bs{\nu}=(3,3)\, , \quad d=4 \,.
\end{equation}

\begin{table}[ht]
  \centering
  \renewcommand{\arraystretch}{1.2}
  \setlength{\tabcolsep}{5pt}
  \begin{tabular}{ccccc||c}
\hline
Limit & Behaviour & $(a_0;\boldsymbol a)$
  & $(\sigma_0^*;\boldsymbol\sigma^*)$ & Type & Region \\
\hline
\multirow{3}{*}{SM}
 & escaping & $\scalingvector{1}{-1,0}$ & $\coefficientvector{8}{-1/8,-3}$
   & Exp.   & Facet ($s$) \\
 & bounded  & $\scalingvector{0}{0,0}$  & $\coefficientvector{-0.030}{38.37,-4.64}$
   & Exp.   & Hard \\
 & bounded  & $\scalingvector{0}{0,0}$  & $\coefficientvector{4.22}{0.625,-0.863}$
   & Exp.   & Hard \\
\hline
\multirow{3}{*}{T}
 & escaping & $\scalingvector{1}{-1,-1}$ & $\coefficientvector{-1/9}{3,6}$
   & Unexp. & Hidden \\
 & bounded  & $\scalingvector{0}{0,0}$   & $\coefficientvector{9.43}{-0.189,0.083}$
   & Exp.   & Hard \\
 & bounded  & $\scalingvector{0}{0,0}$   & $\coefficientvector{1.70}{0.165,-0.755}$
   & Exp.   & Hard \\
\hline
\multirow{3}{*}{PT}
 & escaping & $\scalingvector{1}{-1,-1}$ & $\coefficientvector{1}{1,-2}$
   & Unexp. & Pseudo-hidden \\
 & bounded  & $\scalingvector{0}{0,0}$   & $\coefficientvector{0.829}{-0.347,-0.859}$
   & Exp.   & Hard \\
 & bounded  & $\scalingvector{0}{0,0}$   & $\coefficientvector{19.30}{-0.270,0.218}$
   & Exp.   & Hard \\
\hline
\end{tabular}
  \caption{Critical points of the massive bubble in the small-mass (SM),
    threshold (T) and pseudo-threshold (PT) limits. We give their scalings
    $(a_0;\bs{a})$ and leading coefficients $(\sigma_0^*;\bs{\sigma}^*)$, see
    \cref{eq:puiseux}. The numbers were obtained using $m_1=2$, $m_2=1$, $p^2=\tfrac12$,
    $\tau=1$, $\bs{\nu}=(3,3)$, $d=4$. The type states whether the scaling is expected (Exp.) or
unexpected (Unexp.), as defined in
\cref{sec:crit_point_asymptotics}. The escaping points are given for generic $\bs{\nu}$ in
\cref{eq:bub_cp_SM,eq:bub_cp_PT}. The bounded points are the critical points
of $\G_0$.}
  \label{tab:bubble_cps}
\end{table}
In each limit, the two bounded points are the critical points of $\G_0$ and identify the hard region, $\bs{u_h}=(0,0)$. The escaping points have $a_0=1$ and we compare this with the bound \cref{eq:expected_a0}.
For the small-mass expansion, $\bs{a}=(-1,0)$. The monomials $(m_0;\bs{m})$ of
$\G_{\rm SM}$ are $(0;1,0)$, $(0;0,1)$, $(0;1,1)$, $(0;0,2)$, $(1;2,0)$ and
$(1;1,1)$, so that
\begin{equation}
  m_0+\bs{a}\cdot\bs{m} \in \{-1,\,0,\,-1,\,0,\,-1,\,0\}
  \quad\Rightarrow\quad a_0 \le 1 .
\end{equation}
The bound is saturated, so the scaling is expected, and by
\cref{prop:asym}~(ii) the point identifies the soft
facet region $\bs{u}_s=(-1,0)$.
For the (pseudo-)threshold expansions, $\bs{a}=(-1,-1)$. The monomials of
\cref{eq:Bub_TH_G,eq:Bub_PTH_G} are $(0;1,0)$, $(0;0,1)$, $(0;2,0)$, $(0;0,2)$, $(0;1,1)$
and $(1;1,1)$, so that
\begin{equation}
  m_0+\bs{a}\cdot\bs{m} \in \{-1,\,-1,\,-2,\,-2,\,-2,\,-1\}
  \quad\Rightarrow\quad a_0 \le 2 .
\end{equation}
Here $a_0=1<2$, so the scaling is unexpected: the $\mathcal{O}(\lambda^{-2})$
term $(m_1x_1\mp m_2x_2)^2$ cancels at the critical point, with the upper sign
at threshold and the lower sign at pseudo-threshold.
By \cref{def:hiddenRegion}, both points identify pinch regions, with
$\bs{u}_{\rm hidd}=\bs{u}_{\rm phidd}=(-1,-1)$ and $h_R=-a_0=-1$, in agreement
with \cref{sec:bubble_examples}. As \cref{eq:GR_sgimastar,eq:crit_point_solves_landau}
require, $\bs{\sigma}^*$ lies on the corresponding Landau surface:
$m_1\sigma_1^*=m_2\sigma_2^*$ at threshold ($2\cdot3=1\cdot6$), so
$\bs{\sigma}^*\in S_{\rm hidd}$, and $m_1\sigma_1^*=-m_2\sigma_2^*$ at
pseudo-threshold ($2\cdot1=-1\cdot(-2)$), so $\bs{\sigma}^*\in S_{\rm phidd}$.
The distinction between hidden and pseudo-hidden is that of
\cref{sec:bubble_examples}.
\subsection{Unregulated critical points}\label{sec:unregulated}
Our discussion of the critical points up to this point has assumed the \textit{regulated} condition, namely that $\bs \nu$ is a vector of generic complex numbers. In a surprisingly large number of cases, however, it turns out that $\bs \nu = 0$ is a sufficiently generic point, subject to a set of conditions which are practically testable (see \cite[Appendix A]{Chestnov:2026mpo} for a detailed discussion). Assuming these conditions are satisfied, this specialisation carries many computational advantages. \Cref{eq:crit_points_eqs} reduces to
\begin{equation}\label{eq:crit_point_ideal}
   \bs{x} \frac{\partial \G}{\partial \bs{x}} = 0\,, \qquad 1-x_0\, \G = 0\,.
\end{equation}
Importantly, solutions with $x_i=0$ are now allowed, as $\G$ is no longer forced to vanish if this occurs. The factorised form of the first $N$ equations in \cref{eq:crit_point_ideal} thus allows us to partition the solutions according to which Feynman parameters vanish.

To this end, for each subset $S\subseteq\{1,\ldots,N\}$, we define the restricted Lee--Pomeransky polynomial
\begin{equation*}
    \G_S \equiv \left.\G\right|_{x_j=0\,\,\forall j\notin S}\,.
\end{equation*}
Setting $x_j=0$ for all $j\notin S$ automatically satisfies the corresponding equations in \cref{eq:crit_point_ideal}. Requiring the remaining Feynman parameters to be non-vanishing, we are left with the simpler system
\begin{equation}\label{eq:sector_critical_points}
    \frac{\partial\G_S}{\partial x_i}=0\,, \qquad x_i\neq 0\,,\quad i\in S\,,
    \qquad 1-x_0\G_S=0\,.
\end{equation}
Denoting the solution sets of \cref{eq:crit_point_ideal} and \cref{eq:sector_critical_points} by $\mathcal C$ and $\mathcal C_S$, respectively, and restoring the coordinates $x_j=0$ for $j\notin S$, we therefore have
\begin{equation}\label{eq:sector_partition}
    \mathcal C = \bigsqcup_{S\subseteq\{1,\ldots,N\}}\mathcal C_S\,.
\end{equation}

This partition has a direct physical interpretation. Setting a Feynman parameter $x_i$ to zero corresponds to contracting the associated propagator. Consequently, $\G_S$ is precisely the Lee--Pomeransky polynomial of the sector in which only the propagators indexed by $S$ are retained. Solving \cref{eq:crit_point_ideal} is thus equivalent to solving the unregulated critical point equations \eqref{eq:sector_critical_points} independently for every sector of the Feynman integral family.

Under the assumptions stated above, the number of critical points in $\mathcal C_S$ gives the number of master integrals in sector $S$ itself, excluding those in its subsectors~\cite{Lee:2013hzt}. Counting all the points in $\mathcal C$ recovers the total number of master integrals in the family, as obtained from the regulated equations \eqref{eq:crit_points_eqs}. In practice, working sector by sector can greatly simplify the computation of the critical points. This is because, on average, the sets $\mathcal C_S$ contain far fewer points than $\mathcal C$. The accompanying code~\githubrepo{} implements both the regulated and unregulated prescriptions.

We can now apply the classification of \cref{sec:crit_point_asymptotics} to the solutions of \cref{eq:sector_critical_points} in each sector. For $\bs\nu=0$, however, the identification of scaling vectors in \cref{prop:asym} can fail. Even in the top sector, we may have $\bs a\neq\bs u_R$.

We nevertheless conjecture that the behaviour of escaping critical points still identifies the \emph{type} of region in the expansion of the \emph{master integrals}. Expected scaling signals a facet region, while unexpected scaling signals a pinch region. We discuss how to distinguish hidden from pseudo-hidden regions in \cref{sec:alpha_pos}. 

The restriction to master integrals is important because the distinction between facet and pinch regions depends on the parametric representation. An integral may exhibit a hidden region even if all the master integrals to which it reduces by integration-by-parts identities have only facet regions. In this case, the facet contributions of the master integrals, combined with the reduction coefficients, reproduce the contribution of the hidden region.

An explicit example is the small-mass limit of the pentagon in \cref{sec:pentagon_smallmass}, where \cref{tab:Penta_smallmass,tab:Penta_smallmass_unreg} give the regulated and unregulated critical points, respectively.

\subsection{Example} 
For the bubble at threshold, \cref{eq:sector_critical_points}
has one solution in each of the sectors $\{1\}$, $\{2\}$ and
$\{1,2\}$, in agreement with the three regulated points. The
two tadpoles are bounded, while the top sector has the
escaping point
\begin{equation}
  x_0^*=\frac{4m_1m_2\tau}{(m_1+m_2)^2}\,\lambda\,,\qquad
  \bs x^*=\frac{m_1+m_2}{2\tau\lambda}
  \Big(\frac1{m_1},\frac1{m_2}\Big)\,,
\end{equation}
to leading order in $\lambda.$ It has the \textit{unexpected} scaling $(1;-1,-1)$, so the hidden region is also visible at
$\bs\nu=0$.

\section{Distinguishing Between Pseudo-Hidden and Hidden Regions}\label{sec:alpha_pos}

In the previous section we have proposed an effective method to determine whether pseudo-hidden or hidden regions exist in a particular $\lambda \to 0$ limit. However, as discussed in \cref{sec:regions}, pseudo-hidden regions do not contribute to the MoR expansion. It is thus necessary to filter out such cases. While it is not entirely clear what the precise criterion is that distinguishes whether a region is hidden or pseudo-hidden, it should somehow capture whether the pinch that leads to this region is ``seen'' by the physical contour. Roughly speaking, this means that the solution set, $S_R$, to the Landau equations of the region integral intersects the positive orthant, $\mathbb{R}^N_{>0}$. In practice it will frequently occur that $S_R$ consists of multiple components and we could imagine the different components to correspond to different regions. We will therefore propose the following criterion, which has produced the correct answer in all examples we have checked. Let $S_R^*$ be the irreducible component on which the escaping critical point associated to the region, $R$, lands.\footnote{In all examples we have studied it never happened that the critical point landed on an intersection of components, in which case our criterion would need to be adjusted.} Then we check whether\footnote{We expect this criterion to be necessary quite generally but it may be sufficient only in simple cases. We will make the appropriate notion of ``simple'' more precise in \cref{sec:hiddenscalings}, and this will turn out to actually cover the vast majority of cases of interest. Still it would be interesting to further sharpen the distinction between hidden and pseudo-hidden regions, which we leave for future work.}
\begin{equation}\label{eq:alpha_positivy_decomp}
    S^*_R \cap\mathbb{R}^N_{>0} \stackrel{?}{=} \emptyset\,.
\end{equation}
Determining whether the intersection in \cref{eq:alpha_positivy_decomp} is empty can be difficult. Using the critical point expansion in \cref{eq:puiseux}, we derive three tests that together resolve the vast majority of cases. We resort to cylindrical algebraic decomposition (CAD) only when all three tests are inconclusive. The accompanying code, available in our GitHub repository~\githubrepo, automates all the tests described below.
\subsection{First Symanzik polynomial test}
\label{sec:Utest}
We begin with a simple yet powerful test that can immediately rule out alpha positivity for many examples where $\G_R$ is most complicated. To this end, write
\begin{equation}
    \G_R = \mathcal{U}_R + \mathcal{F}_R\,,
\end{equation}
where $\mathcal{U}_R$ and $\mathcal{F}_R$ are the sums of the monomials that survive from $\mathcal{U}$ and $\mathcal{F}$, respectively, under the rescaling $\bs u_R$. Since $\mathcal{U}_R$ and $\mathcal{F}_R$ are polynomials of degrees $L$ and $L+1$, respectively, it follows that
\begin{equation}
    \sum_i x_i\, \frac{\partial\G_R}{\partial x_i}(\bs x) = L\, \mathcal{U}_R(\bs x) + (L+1)\,\mathcal{F}_R(\bs x)\,.
\end{equation}
From \cref{eq:SR} one then has that
\begin{equation}
    0 = \sum_i x_i\, \frac{\partial\G_R}{\partial x_i}(\bs x) = L\, \mathcal{U}_R(\bs x) + (L+1)\,\mathcal{F}_R(\bs x) = -\,\mathcal{U}_R(\bs x)\,,
\end{equation}
for every $\bs x\in S_R$, where we used $\G_R(\bs x) = 0$ in the last equality. We thus conclude that any $\bs x\in S_R$ must be such that
\begin{equation}\label{eq:U_positivity}
    \mathcal{U}_R(\bs x) = 0\,.
\end{equation}
By definition, all monomials in $\mathcal{U}_R$ have positive coefficients. If $\mathcal{U}_R\not\equiv 0$, then $\mathcal{U}_R(\bs x)>0$ whenever $x_i>0$ for all $i$. It thus follows from \cref{eq:U_positivity} that $S_R\cap \mathbb{R}_{>0}^N=\emptyset$. In particular this holds for every irreducible component of $S_R$.
Thus, pinch regions for which $\mathcal{U}_R \not\equiv 0$ can immediately be identified as pseudo-hidden. As an immediate consequence, no purely second-type singularities can produce hidden regions. In such cases $\bs a = 0$ which implies $\mathcal{U}_R = \mathcal{U}$. 
\subsection{Affine Landau solutions}\label{sec:planar-landau-sols}

By construction we have $\bs \sigma^* \in S_R^*$,
while the exact location of $\bs\sigma^*$ on $S_R^*$ depends on the choice of the propagator powers $\bs \nu$. If, for example, $\bs \nu$ is chosen such that $\bs \sigma^* \in \mathbb{R}^N_{>0}$, then the intersection in \cref{eq:alpha_positivy_decomp} is non-empty, and thus this critical point identifies a hidden region.

It is clear that the converse need not hold, as $S_R^*$ may well intersect the positive orthant even if $\bs\sigma^*$ lies outside it. Nevertheless, in the vast majority of cases, we observe that $S_R^*$ is given by an affine subspace  (a linear subspace, possibly shifted away from the origin by a
fixed vector). In such cases, the problem of determining whether $S_R^*$ intersects the positive orthant reduces to solving a system of linear inequalities.

To this end, suppose that $S_R^*$ is an affine subspace and let $\bs\delta$ be such that $\bs\sigma^*+\bs\delta \in S_R^*$. Then the entire line $\bs\sigma^*+t\bs\delta$ is contained in $S_R^*$, and thus, for any $t$, we have that
\begin{equation}
    \G_R(\bs\sigma^*+t\bs\delta)=0\,,\qquad
    \nabla\G_R(\bs\sigma^*+t\bs\delta)=\bs 0\,.
\end{equation}
Differentiating with respect to $t$ and setting $t=0$ gives 
\begin{equation}
    \nabla\G_R(\bs\sigma^*)\cdot\bs\delta=0\,,\qquad
    H_R(\bs \sigma^*)\cdot\bs\delta=\bs 0\,,
\end{equation}
where $H_R$ denotes the Hessian of $\G_R$. Note that the first equation is automatically satisfied for any $\bs\delta$, as $\nabla\G_R(\bs\sigma^*)=\bs 0$ by \cref{eq:crit_point_solves_landau}. From the remaining $N$ equations we thus find that
\begin{equation}
    \bs\delta \in \operatorname{Null}\left[H_R(\bs\sigma^*)\right]\,.
\end{equation}
Let $\mathcal{N}(\bs\sigma^*)$ be a matrix whose columns form a basis for the null space defined above. Then $\bs\delta=\mathcal{N}(\bs\sigma^*)\cdot\bs\rho$ for some $\bs\rho$. 

We can hence check whether $S_R^*$ is indeed an affine subspace by simply checking whether
\begin{equation}
\label{eq:affineSubspaceCheck}
    \bs\sigma^*+\mathcal{N}(\bs\sigma^*)\cdot\bs\rho \in S_R^* \,,
\end{equation}
for any $\bs\rho$. This can be done straightforwardly by substituting the above parametrisation into \cref{eq:SR} and checking that $\G_R$ and its first derivatives vanish identically in $\bs\rho$. If this is the case, \cref{eq:alpha_positivy_decomp} reduces to solving the following system of linear inequalities for $\bs\rho$:
\begin{equation}
    \bs\sigma^*+\mathcal{N}(\bs\sigma^*)\cdot\bs\rho > \bs 0\,.
\end{equation}
Note that we could falsely conclude that $S_R^*$ is not an affine subspace, because it could be a proper affine subspace of the space in \cref{eq:affineSubspaceCheck}. This will however only lead us to overestimate the complexity of $S_R^*$ and not lead to a false verdict.

\subsection{Landau solutions from rescaling symmetries}
\label{sec:landau-sols-from-rescaling}

It may also occur that $S_R^*$ is not an affine subspace, but positivity may be determined by symmetry arguments. To this end recall that $\G_R(\bs x)$ is quasi-homogeneous. That is, there exist vectors $\bs \omega\in \mathbb{C}^N$ such that
\begin{equation}\label{eq:quasi_homogenous_G_rescaling}
    \G_R(t^{\bs \omega}\, \bs x) = t^h\, \G_R(\bs x)\,,
\end{equation}
for all $t\in \mathbb{R}_{>0}$ and some exponent $h\in \mathbb{C}$. By the homogeneity of the operator $x_i \partial_i$ together with the fact that the rescalings are continuously connected to the identity, it follows straightforwardly that
\begin{equation}\label{eq:sr_rescaling_symmetry}
    \bs p \in S_R^* \implies t^{\bs \omega}\, \bs p \in S_R^*,
\end{equation}
for any $\bs \omega$ satisfying \cref{eq:quasi_homogenous_G_rescaling}. Define $T_{\G_R}$ as the vector space containing all possible rescaling weights $\bs \omega$:
\begin{equation}
    T_{\G_R} = \{\bs \omega \in \mathbb{C}^N \,\,|\,\, \G_R(t^{\bs \omega}\, \bs x) = t^h\, \G_R(\bs x) \text{ for all } t\in\mathbb{R}_{>0} \text{ and some } h\in \mathbb{C}\}\,.
\end{equation}
By \cref{eq:sr_rescaling_symmetry} it is clear that $\dim S_R^* \geq \dim T_{\G_R}$. Crucially, if $\dim S_R^* = \dim T_{\G_R}$ then every point in $S_R^*$ can be mapped to any other by a (continuous) symmetry. Checking positivity then amounts to testing whether there exists a pair $(t,\bs \omega)$ such that 
\begin{equation}\label{eq:t_map_condition}
    t^{\bs \omega} \, \bs\sigma^*>\bs 0\,.
\end{equation}
This condition is simple to test for in practice. It remains to show how to compute $\dim S_R^*$ and $\dim T_{\G_R}$, to certify the validity of the check. Fortunately, we derive a simple sufficient criterion for the equality $\dim S_R^* = \dim T_{\G_R}$. Indeed, $\dim S_R^*$ coincides with the dimension of the tangent space at any (non-singular) point of $S_R^*$, and is thus bounded by
\begin{equation}
    \dim S_R^* \leq \mathrm{rank}(\mathcal{N}(\bs \sigma^*))\,.
\end{equation}
For $\dim T_{\G_R}$, it can instead be shown that
\begin{equation}
    \dim T_{\G_R}=N-\mathrm{rank}\begin{pmatrix}
\bs m_1-\bs m_0\\
\vdots\\
\bs m_k-\bs m_0
\end{pmatrix}\quad \text{where} \quad \G_R = \sum_{i=0}^{k}c_i(\bs s)\, \bs x^{\bs m_i}\,,
\end{equation}
or equivalently
\begin{equation}
    \dim T_{\G_R}=N-\dim(\mathrm{Newt}(\G_R))\,,
\end{equation}
where the Newton polytope \textit{only} in the $\bs x$ variables is considered. Now since $\dim T_{\G_R}\leq \dim S_R^*\leq \mathrm{rank}(\mathcal{N}(\bs \sigma^*))$, we can infer the desired equality from the equality of $\dim T_{\G_R}$ and $\mathrm{rank}(\mathcal{N}(\bs \sigma^*))$.

\subsection{Cylindrical algebraic decompositions}\label{sec:CA}

We have now established a few simple checks which can decide whether a region is hidden or pseudo-hidden in many cases. Precisely, the test in \cref{sec:Utest} provides a sufficient criterion for a region to be pseudo-hidden, and the tests in \cref{sec:planar-landau-sols} and \cref{sec:landau-sols-from-rescaling} provide sufficient criteria for a region to be hidden.

If none of the preceding tests is conclusive, we aim to decide \cref{eq:alpha_positivy_decomp} via a cylindrical algebraic decomposition (CAD). To this end we first explicitly identify the irreducible components of $S_R$ by performing a primary decomposition of the Landau ideal for $\G_R$, generated by the polynomials in \cref{eq:crit_point_solves_landau}. The minimal prime ideals obtained in this way define the irreducible components of $S_R$.

Let $f_1,\ldots,f_m$ generate one of these prime ideals. The corresponding component contains $\bs\sigma^*$ precisely when $f_1(\bs\sigma^*)=\cdots=f_m(\bs\sigma^*)=0$. For the component $S_R^*$ satisfying this condition (which we assume to be unique), we use a CAD to decide whether
\begin{equation}
    \exists\,\bs x\in\mathbb R^N_{>0}\quad\text{such that}\quad
    f_1(\bs x)=\cdots=f_m(\bs x)=0\,.
\end{equation}

Although both decompositions can be computationally expensive in general, we found this procedure to be very fast in every example we considered for which the methods above could not give a definite conclusion. Indeed, by \cref{eq:face}, only those terms of $\G$ which contribute at the lowest power of $\lambda$ after rescaling enter $\G_R$. In practice, this makes $\G_R$ much simpler than $\G$, even for rather complicated graphs. 
\subsection{Example}
We apply the tests described in the previous subsections to the threshold (upper sign) and the pseudo-threshold (lower sign) of the bubble, for which $\G_R=(m_1x_1\mp m_2x_2)^2$. In both cases $\mathcal{U}_R=0$, so the test of \cref{sec:Utest} is inconclusive. For $m_1=2$ and $m_2=1$ the null space of the Hessian is spanned by $(1, \pm2)$, and $S_R^*$  is affine. With
the critical points $\bs{\sigma^*}=(3,6)$ and
$\bs{\sigma^*}=(1,-2)$ of \cref{sec:bubble_example_sec3},
respectively, \cref{sec:planar-landau-sols} gives the lines
\begin{equation}
  (3+\rho,\,6+2\rho)\qquad\text{and}\qquad
  (1+\rho,\,-2-2\rho)\,.
\end{equation}
Here $S_R=\{m_1x_1=\pm m_2x_2\}$ is itself a line, so these
parametrise all of $S_R^*=S_R$, and the test can decide whether the region is hidden or pseudo-hidden. The first line contains positive points, for
example at $\rho=0$, so the threshold pinch is hidden. On
the second line, $x_2=-2x_1$, so the two coordinates are never
both positive, and the pseudo-threshold pinch is
pseudo-hidden, in agreement with \cref{sec:bubble_examples}. 

\subsection{Master integrals before and after a region expansion}

The results of \cref{sec:result} allow us to draw an important connection between the number of master integrals before and after a region expansion. To this end, let $(-1)^N\chi$ be the number of master integrals for $\bs I(\bs s)$ and let $(-1)^N\chi_R$ be the number for a given region $R$.
\begin{proposition}\label{prop:MIequality}
    \leavevmode
    \begin{itemize}
        \item[(i)] Summing over all facet, hidden and pseudo-hidden regions, we have 
        \begin{equation}
            \sum_R \chi_R = \chi\,.
        \end{equation}
        \item[(ii)] Restricting the sum to the facet and hidden regions contributing to the MoR expansion, we have
        \begin{equation}
            (-1)^N \sum_{R\in \mathrm{MoR}} \chi_R \leq (-1)^N\chi\,,
        \end{equation}
        with strict inequality whenever pseudo-hidden regions are present.
    \end{itemize}
\end{proposition}

The claims follow directly from \cref{prop:asym} and \cref{def:hiddenRegion}. The important part is that the critical points of the original integrand turn into critical points of the region integrands, as shown in \cref{sec:crit_points_and_MOR} both for critical points with expected and with unexpected scaling. The number of critical points equals the signed Euler characteristic and hence the number of master integrals.\footnote{Recall our assumption made at the end of  \cref{sec:crit_points_and_MOR}.} Note that part (ii) of \cref{prop:MIequality} immediately follows from (i) since each pseudo-hidden region, $R$, accounts for $(-1)^N\chi_R>0$ master integrals but does not contribute to the MoR expansion.

\Cref{prop:MIequality} has an important physical interpretation. While the Euler characteristic is insensitive to the choice of integration contour, the regions contributing to the MoR expansion depend explicitly on it. A complete region expansion on the physical sheet may therefore produce fewer master integrals than the original integral family. The missing master integrals are accounted for precisely by pseudo-hidden regions, which may become relevant upon analytic continuation to another sheet.

\section{Determining Hidden Region Scalings}
\label{sec:hiddenscalings}
In this section we will give propositions and algorithms for the extraction of the exponents of a hidden region from its critical point data alone. For this we require properties about the hidden region integrands, and the scalings of their normal coordinates. These strongly depend on the complexity of the hidden region. Motivated by the examples we studied, we will start this section by proposing several different types of hidden regions: simple, nested and degenerate. All algorithms described below are implemented in the GitHub repository \githubrepo{} accompanying this manuscript.

\subsection{Types of hidden regions}\label{sec:Hidden_r_types}

We start by continuing the expansion of \cref{eq:face} to higher orders,
\begin{equation}\label{eq:layers}
\G(\lambda^{\bs u_R}\bs x,\lambda^{\bs w}\bs s)
=\lambda^{p_R}\Big[\G_R(\bs x)+\sum_{k>0}\lambda^{k}\,\G_R^{(k)}(\bs x)\Big]\,.
\end{equation}
Now set $\bs x=\bs\sigma+\bs\eta$ with $\bs\sigma\in S_R$ as in \cref{eq:pinchgen}, and expand in the displacement
$\bs\eta$:
\begin{equation}\label{eq:etaexp}
\lambda^{-p_R}\,\G
=\underbrace{\G_R(\bs\sigma)+\bs\eta\cdot\partial\G_R(\bs\sigma)}_{=\,0\text{ on }S_R}
+\tfrac12\,\bs\eta^{T}H_R(\bs\sigma)\,\bs\eta+\mathcal O(\eta^3)
+\sum_{k>0}\lambda^{k}\,\Big[\G_R^{(k)}(\bs\sigma)+\bs\eta\cdot\partial\G_R^{(k)}(\bs\sigma)+\dots\Big]\,,
\end{equation}
where $(H_R)_{ij}(\bs\sigma)=\partial_i\partial_j\G_R(\bs\sigma)$ is the Hessian of $\G_R$. The polynomials
$\G_R^{(k)}(\bs\sigma)$ depend neither on $\bs\eta$ nor on $\lambda$; they are the corrections to $\G_R$ on $S_R$.
In the region, $\G$ is of order $\lambda^{h_R}$ (see \cref{eq:pinchlead}), and we write
\begin{equation}\label{eq:kappadef}
\kappa_R=h_R-p_R>0 \,,
\end{equation}
for its suppression relative to \cref{eq:face}.

We call a hidden region \emph{simple} if $H_R$ has rank $c_R$,  so that the quadratic form $\tfrac12 \bs \eta^TH_R\bs\eta$ is non-degenerate in the directions normal to $S_R$, and if the corrections to $\G_R$ on $S_R$ start at the order $\lambda^{\kappa_R}$, with a
term $\lambda^{\kappa_R}g_\kappa(\bs\sigma)$. Typically this is already the first correction, $\kappa_R=1$ and
$g_\kappa=\G_R^{(1)}$.\footnote{If the first corrections vanish on $S_R$, then $\kappa_R>1$ and the terms linear in
$\bs\eta$ contribute to $g_\kappa$ as well. In this case one can shift $\bs \eta\to \bs\eta +\bs c$ to absorb the linear term into the Hessian term $\bs \eta^T H_R \bs \eta$.}
The quadratic term is of the same size for $\bs\eta=\lambda^{\kappa_R/2}\hat{\bs\zeta}$, so that all normal directions
scale in the same way, and 
\begin{equation}\label{eq:simple}
v_{R,j}=\tfrac12\,\kappa_R\,,\qquad
P_R=\tfrac12\,\hat{\bs\zeta}^{T}H_R(\bs\sigma)\,\hat{\bs\zeta}+g_\kappa(\bs\sigma)\,.
\end{equation}
For $\kappa_R=1$ the remaining terms of \cref{eq:etaexp} are smaller by a factor $\lambda^{1/2}$.
An example is the threshold region of the massive bubble, \cref{eq:Bub_TH_G}. With $\bs u_R=(-1,-1)$,
\begin{equation}\label{eq:bubtype}
\G(\lambda^{-1}\bs x)=\lambda^{-2}\,\big[\delta^2+\lambda\,(x_1+x_2-\tau\,x_1x_2)\big]\,,\qquad
\delta=m_1x_1-m_2x_2\,,
\end{equation}
so that $p_R=-2$, $\G_R=\delta^2$, and $S_R$ is the line $\delta=0$, with $c_R=1$. The Hessian of $\delta^2$ has
rank $1$, and the first correction does not vanish on $S_R$ except at isolated points. Hence the region is simple,
with $\kappa_R=1$, $\delta\sim\lambda^{1/2}$ and $h_R=-1$.

Two things can go wrong. If the corrections on $S_R$ start at a lower order than $\lambda^{\kappa_R}$, the region is
located where the first of them has a pinch of its own inside $S_R$. Directions along $S_R$ then have to be rescaled
as well, with smaller powers of $\lambda$ than the normal ones; we call such a region \emph{nested}. If the rank of
$H_R$ is smaller than $c_R$,
we call such a region
\emph{degenerate}. We know of no Feynman integral with a degenerate region.

\subsection{Overall scalings from critical points}

Let $\Phi=\log\big(\bs x^{\bs\nu}\,\G^{-d/2}\big)$ be the logarithm of the integrand, so that $\omega=\mathrm{d}\Phi$ in
\cref{eq:chi1}, and let $M$ be its Hessian at the critical point in logarithmic variables,
\begin{equation}\label{eq:MPhi}
M_{ij}(\lambda)=\frac{\partial^2\Phi}{\partial\log x_i\,\partial\log x_j}\bigg|_{\bs x=\bs x^*(\lambda)}
=-\frac d2\,\frac{x_i^*x_j^*\,\partial_i\partial_j\G(\bs x^*)}{\G(\bs x^*)}-\nu_i\,\delta_{ij}+\frac2d\,\nu_i\nu_j\,,
\end{equation}
where the first derivatives of $\G$ were eliminated with \cref{eq:crit_points_eqs}.

\begin{proposition}\label{prop:exponent}
Let $\bs x^*(\lambda)$ be a critical point belonging to a hidden region $R$. If, in the variables
$\bs x'=(\bs\rho,\hat{\bs\zeta})$ of \cref{eq:pinchlead}, it tends for $\lambda\to0$ to a non-degenerate critical point of the
leading integrand of the region, $\bs\sigma(\bs\rho)^{\bs\nu}\,P_R(\bs\rho,\hat{\bs\zeta})^{-d/2}$, then the exponent of
the region follows from the critical-point data:
\begin{equation}\label{eq:eRcrit}
e_R=\bs u_R\cdot\bs\nu-\tfrac d2\,h_R-\frac12\,\lim_{\lambda\to0}\frac{d\log\det M}{d\log\lambda}\,,
\end{equation}
where $\bs u_R=\bs a$ and $h_R=-a_0$ are read off from $\bs x^*(\lambda)$ and $x_0^*(\lambda)$.
\end{proposition}

The limit is the leading power of $\lambda$ in $\det M$. It equals $-2\sum_jv_{R,j}$, summed over all rescaled
directions: in the variables of the region the Hessian of $\Phi$ is finite and non-degenerate, and the rescaling of
the direction $j$ contributes a factor $\lambda^{-2v_{R,j}}$ to $\det M$. Neither $S_R$ nor its codimension has to
be known. The assumption holds for simple and for nested regions, if the limit point is in addition a
non-degenerate critical point along the singular surface, as is the case for generic $\bs\nu$. It can fail for degenerate regions. For a simple region the limit can be given in closed form. Let
\begin{equation}\label{eq:hessian}
(H_R)_{ij}=\frac{\partial^2\G_R}{\partial x_i\,\partial x_j}\bigg|_{\bs x=\bs\sigma^*} \,,
\end{equation}
be the Hessian of $\G_R$ at $\bs\sigma^*$, and let $c_R$ be the codimension of $S_R$ at $\bs\sigma^*$.

\begin{corollary}\label{cor:exponent}
If the region is simple, that is, if $\mathrm{rank}\,H_R=c_R$ and $g_\kappa(\bs\sigma^*)\neq0$ in \cref{eq:simple},
then \cref{eq:eRcrit} reduces to
\begin{equation}\label{eq:eRsmooth}
e_R=\bs u_R\cdot\bs\nu-\tfrac d2\,h_R+\tfrac12\,c_R\,\kappa_R\,,\qquad \kappa_R=h_R-p_R\,,
\end{equation}
where $p_R$ is the expected scaling of \cref{eq:face} for $\bs u_R$. In the typical case where $\G_R^{(1)}(\bs\sigma^*)\neq 0$, one has $\kappa_R=1$.
\end{corollary}

Agreement between \cref{prop:exponent} and \cref{cor:exponent} suggests that the region is simple.

\subsection{Example}
We return to the threshold region of the bubble, for which we found $\bs u_R=(-1,-1)$, $h_R=-1$ and $c_R=\kappa_R=1$ in \cref{sec:Hidden_r_types}. We thus have
\begin{equation}
    e_R=-\nu_1-\nu_2+\frac{d}{2}+\frac{1}{2} \, ,
\end{equation}
which is $\frac{1}{2}-\varepsilon$ for $\nu_i = 1$, in agreement with \cref{sec:bubble_examples}. The same result follows from \cref{prop:exponent}, which uses the critical point alone. For the values of \cref{sec:bubble_example_sec3} we find $\det M = 64 / \lambda$ at leading order, so that the last term in \cref{eq:eRcrit} is $+\frac{1}{2}$.

\section{Examples}\label{sec:examples}

In this section we will illustrate our method with examples ranging from the one-loop triangle to the three-loop crown, covering threshold, small-mass, collinear, soft, Regge, and wide-angle limits. We use the accompanying code~\githubrepo{} to extract the critical point scalings and identify the corresponding regions automatically.
In every example we reproduce all hidden regions known in the literature, and our exponents $e_R$ agree with the known ones wherever available. In addition, we identify two hidden regions which, to our knowledge, have not been identified before. Both appear in the two-loop fish integral, in the combined multi-Regge and near-planar limit of \cref{sec:fishMRK} and in the central-soft limit of \cref{sec:fishCS}.

For each example we list the regulated critical points grouped by their scalings. Expected scalings correspond to the hard and facet regions by \cref{prop:asym}, and unexpected ones to the pinch regions by \cref{def:hiddenRegion}. For the pinch regions we then determine the exponent $e_R$ with the results of \cref{sec:hiddenscalings}, namely \cref{prop:exponent,cor:exponent}, and decide whether they are hidden or pseudo-hidden with the tests of \cref{sec:alpha_pos}. We show these steps in detail for the triangle and pentagons, and only state the results for the remaining examples. The exponents in the tables are evaluated at $\nu_j=j$ and $d=4-2\varepsilon$, while leading coefficients $\bs{\sigma^*}$ are computed at generic values of $\bs\nu$. A note on notation: where a region has an established name
in the literature, we use it in the tables, e.g.\ $c$ for
collinear, $s$ for soft, $G$ for Glauber and $L$ for
Landshoff, where the last two are hidden regions in all our
examples. Other hidden regions are denoted by HR, with a number if there is more than one in the example. The labels refer to the
example at hand.

\subsection{Triangle}
\begin{figure}[!ht]
    \centering
    \includegraphics[width=0.3\linewidth]{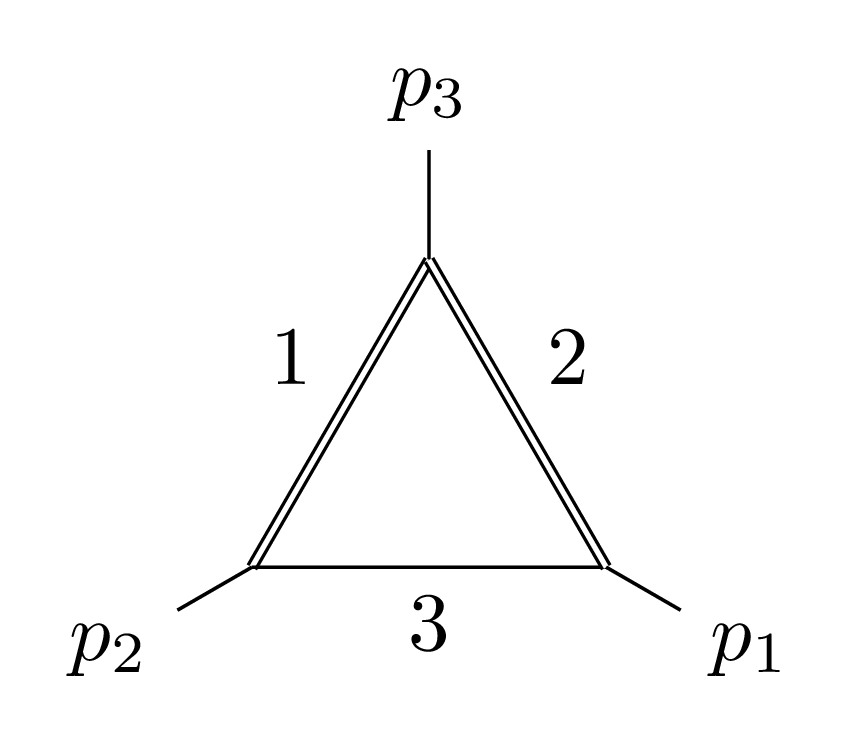}
    \caption{The one-loop triangle with two massive propagators.}
    \label{fig:triangle}
\end{figure}
We consider the one-loop triangle in \cref{fig:triangle} with two massive propagators, $x_1$ of mass $m_1$ and
$x_2$ of mass $m_2$, and a massless propagator $x_3$, near the threshold of the massive cut.
The external leg at the vertex joining $x_1$ and $x_2$ has $p_3^2 = s$. The other two legs are
massless, and
\begin{equation}
  s = (m_1+m_2)^2 + \lambda\tau\,, \qquad \lambda\to0\,,
\end{equation}
i.e., $\bs{s} = (\tau, m_1^2, m_2^2)$ and $\bs{w} = (1,0,0)$. Threshold expansions of this kind were
first studied with the MoR in \cite{Beneke:1997zp}. With
$\delta = m_1x_1 - m_2x_2$ the Lee--Pomeransky polynomial is
\begin{equation}
  \mathcal{G}(\bs{x},\lambda^{\bs{w}}\bs{s})
  = x_1 + x_2 + x_3 + \delta^2 + \big(m_1^2x_1 + m_2^2x_2\big)\,x_3 - \lambda\tau\,x_1x_2\,.
  \label{eq:triangleG}
\end{equation}
We find four regulated critical points, which fall into two groups based on their scaling, listed in \cref{tab:triangle}.
\begin{table}[ht]
\centering
\begin{tabular}{ccc||cc}
\hline
\multirow{2}{*}{Scaling $(a_0;\boldsymbol{a})$} & Number & \multirow{2}{*}{Type} & \multirow{2}{*}{Region} & \multirow{2}{*}{$e_R$} \\
 & of points & & & \\
\hline
$\scalingvector{0}{0,0,0}$    & 3 & Exp.   & Hard   & $0$ \\
$\scalingvector{1}{-1,-1,0}$  & 1 & Unexp. & Hidden & $-\tfrac12-\varepsilon$ \\
\hline
\end{tabular}
\caption{Regulated critical points of the two-mass triangle at threshold, \cref{eq:triangleG},
grouped by scaling. The type states whether the scaling is expected (Exp.) or
unexpected (Unexp.), as defined in \cref{sec:crit_point_asymptotics}. The exponents
$e_R$ are evaluated at $\nu_j=j$ and $d=4-2\varepsilon$.}
\label{tab:triangle}
\end{table}

As for the massive bubble, the Newton polytope finds only the hard region.
The limits of the three bounded points are the critical points of $\mathcal{G}_0$. The escaping point has \textit{unexpected} scaling, $a_0=1<2$, as the
$\mathcal{O}(\lambda^{-2})$ term $\delta^2$ cancels on the pinch, and identifies a
pinch region with $\bs u_{\rm thr}=\bs a=(-1,-1,0)$.

To determine the exponent of this region, we rescale $\bs x\to\lambda^{\bs u_{\rm thr}}\bs x$ in \cref{eq:triangleG},
\begin{equation}
  \mathcal{G}(\lambda^{\bs u_{\rm thr}}\bs x,\lambda^{\bs w}\bs s)
  =\lambda^{-2}\Big[\delta^2+\lambda\big(x_1+x_2+(m_1^2x_1+m_2^2x_2)\,x_3-\tau x_1x_2\big)+\lambda^2x_3\Big]\,,
  \label{eq:triangle-rescaled}
\end{equation}
from which we read off $p_{\rm thr}=-2$ and
\begin{equation}
  \mathcal{G}_{\rm thr}=(m_1x_1-m_2x_2)^2\,,\qquad
  S_{\rm thr}=\{\bs x\in(\mathbb{C}^*)^3:\ m_1x_1=m_2x_2\}\,.
  \label{eq:triangle-GR}
\end{equation}
The surface $S_{\rm thr}$ has codimension $c_{\rm thr}=1$, which equals the rank of the
Hessian of $\mathcal{G}_{\rm thr}$. The critical point gives $h_{\rm thr}=-a_0=-1$, so that
$\kappa_{\rm thr}=h_{\rm thr}-p_{\rm thr}=1$, in agreement with the first correction in
\cref{eq:triangle-rescaled}, which does not vanish on $S_{\rm thr}$ except at special
points. The pinch is therefore simple in the sense of \cref{sec:Hidden_r_types}, and
\cref{cor:exponent} gives
\begin{equation}
  e_{\rm thr}=\bs u_{\rm thr}\cdot\bs\nu-\frac d2\,h_{\rm thr}
  +\frac12\,c_{\rm thr}\,\kappa_{\rm thr}
  =-\nu_1-\nu_2+\frac d2+\frac12\,.
  \label{eq:triangle-eR}
\end{equation}
For $\nu_j=j$ and $d=4-2\varepsilon$ this is $-\frac12-\varepsilon$, as listed in
\cref{tab:triangle}, while for $\nu_j=1$ it is $\frac12-\varepsilon$, the same as for the
bubble at threshold. The same result follows from \cref{prop:exponent}, since
$\det M\propto\lambda^{-1}$ at the critical point.

It remains to distinguish whether this pinch region is hidden or pseudo-hidden, as detailed in \cref{sec:alpha_pos}. The test of \cref{sec:Utest} is a sufficient but not necessary test for a pinch region to be pseudo-hidden. Here, $\mathcal{G}_{\rm thr}$ contains no monomials from $\mathcal{U}$, so $\mathcal{U}_{\rm thr}=0$ and this test is inconclusive.

On the other hand, we find that for
$\bs\nu=(\frac{22}{7},\frac{34}{11},\frac{40}{13})$, $d=4$, $\tau=1$ and $m_1=m_2=1$, the critical point sits at $\bs{\sigma^*}\approx(1.59,\,1.59,\,-0.579)$ and lies on the Landau surface $S_{\rm{thr}}$ of \cref{eq:triangle-GR}. This surface is irreducible, so $S^*_{\rm thr}=S_{\rm thr}$. It passes through the positive orthant, as demonstrated explicitly by the point
$(1,1,1)\in S^*_{\rm thr}\cap\mathbb{R}^3_{>0}$. Therefore $S^*_{\rm thr}\cap\mathbb{R}^3_{>0}\neq\emptyset$,
and the region is hidden.

Here this test already establishes that the region is hidden, but for completeness
we also demonstrate the rescaling symmetry argument from
\cref{sec:landau-sols-from-rescaling}. For $m_1=m_2=1$, $\mathcal{G}_{\rm thr}=(x_1-x_2)^2$ is
independent of $x_3$, so it is invariant under the transformation $x_3\rightarrow tx_3$ with $t\in \mathbb{C}^*$, and we choose $t=\exp(i\pi)$, which takes
$\bs{\sigma^*}\approx(1.59,\,1.59,\,-0.579)$ to
$(1.59,\,1.59,\,0.579)\in\mathbb{R}^3_{>0}$. This new point still lies on $S^*_{\rm thr}$, so
we again find that the region is hidden. If all of these tests are inconclusive, we use
cylindrical algebraic decomposition (see \cref{sec:CA}).

\subsection{Pentagons}
\begin{figure}[ht]
    \centering
    \includegraphics[width=0.3\linewidth]{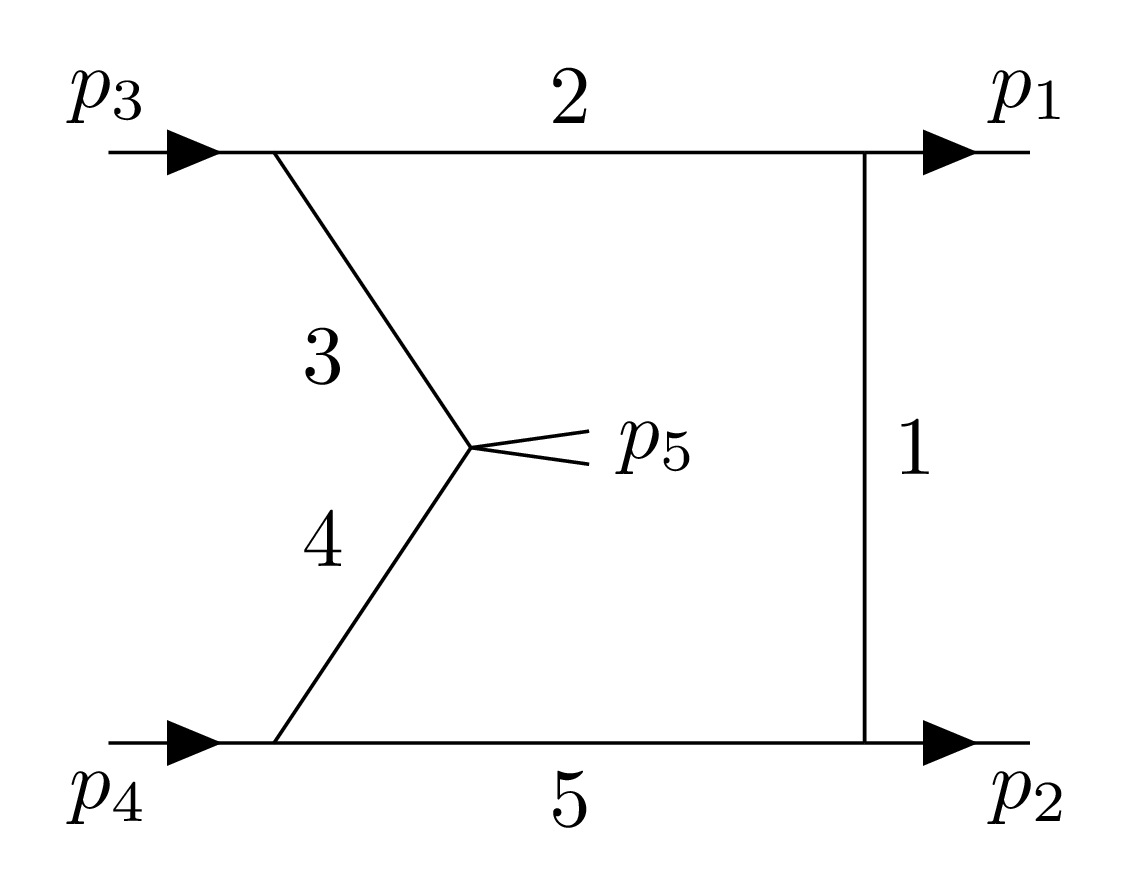}
    \caption{The one-loop pentagon.}
    \label{fig:Pentagon}
\end{figure}

Let us now consider the one-loop five-point integral, the pentagon, shown in \cref{fig:Pentagon}. 

\subsubsection{Small-mass limit}\label{sec:pentagon_smallmass}
First we consider the pentagon in the limit where the mass of edge 1 becomes small, studied in \cite{Jantzen:2012mw, Ma:2025emu},
in the following kinematic setup 
\begin{equation}
\begin{aligned}
  &p_3 = 2p_1\,, \qquad p_4 = 2p_2\,, \qquad p_5 = p_1 + p_2\,, \qquad p_1^2 = p_2^2 = 0\,,\\[2pt]
  &s \equiv p_5^2 = 2\,p_1\!\cdot p_2\,, \qquad
   m_1^2 = \lambda s\,, \qquad m_i^2 = 0 \quad (i \neq 1)\,,
   \label{eq:Penta_smallmass_kinematics}
\end{aligned}
\end{equation}
for which the Lee--Pomeransky polynomial $\G$ becomes
\begin{equation}\label{eq:Penta_smallmass_G}
\begin{aligned}
\mathcal{G}(\bs{x},\lambda^{\bs{w}}\bs{s})={}&x_1 + x_2 + x_3 + x_4 + x_5+ s\, (x_2-x_3)\,(x_4-x_5)\\
&+\lambda \,s\, x_1 (x_1 + x_2 + x_3 + x_4 +  x_5) \, .
\end{aligned}
\end{equation}

We find nine regulated critical points with four distinct scalings, listed in \cref{tab:Penta_smallmass}.

\begin{table}[!ht]
\centering
\begin{tabular}{ccc||cc}
\hline
\multirow{2}{*}{Scaling $(a_0;\boldsymbol{a})$} & Number & \multirow{2}{*}{Type} & \multirow{2}{*}{Region} & \multirow{2}{*}{$e_R$} \\
 & of points & & & \\
\hline
$\scalingvector{0}{0,0,0,0,0}$       & 4 & Exp.   & Hard            & $0$ \\
$\scalingvector{1}{-1,-1,-1,0,0}$    & 2 & Exp.   & Facet ($c_1$)   & $-4-\varepsilon$ \\
$\scalingvector{1}{-1,0,0,-1,-1}$    & 2 & Exp.   & Facet ($c_2$)   & $-8-\varepsilon$ \\
$\scalingvector{1}{-1,-1,-1,-1,-1}$  & 1 & Unexp. & Hidden ($G$)    & $-12-\varepsilon$ \\
\hline
\end{tabular}
\caption{Regulated critical points of the pentagon in the small-mass limit,
\cref{eq:Penta_smallmass_kinematics}, grouped by their scaling. The notation is as in
\cref{tab:triangle}.}
\label{tab:Penta_smallmass}
\end{table}

We now compare with the Newton polytope method. The polytope of $\G$ has three lower facets: the hard region and two regions collinear to $p_1$ and $p_2$, labelled $c_1$ and $c_2$, in agreement with \cite{Jantzen:2012mw}.\footnote{They agree after a constant shift $c\,\mathbf 1^5$. Jantzen et al.\ \cite{Jantzen:2012mw} work in the projective Feynman representation, where scaling vectors are only defined modulo $c\,\mathbf 1^n$.} Since $\G$ has coefficients of mixed signs, hidden regions are not excluded, and indeed a Glauber region is known to contribute \cite{Jantzen:2012mw, Ma:2025emu}. The region vectors of \cite{Jantzen:2012mw, Ma:2025emu} are in one-to-one correspondence with the critical point scalings in \cref{tab:Penta_smallmass}, in agreement with \cref{prop:asym,def:hiddenRegion}.

The last point has \textit{unexpected} scaling, $a_0=1<2$, and identifies a pinch region with $\bs u_G=\bs a=(-1,-1,-1,-1,-1)$. Rescaling $\bs x\to\lambda^{\bs u_G}\bs x$ in \cref{eq:Penta_smallmass_G} gives
\begin{equation}
  \mathcal{G}(\lambda^{\bs u_G}\bs x,\lambda^{\bs w}\bs s)
  =\lambda^{-2}\Big[s\,(x_2-x_3)(x_4-x_5)
  +\lambda\,(1+s\,x_1)(x_1+x_2+x_3+x_4+x_5)\Big]\,,
  \label{eq:Penta_smallmass_rescaled}
\end{equation}
so that $p_G=-2$ and
\begin{equation}
  \mathcal{G}_G=s\,(x_2-x_3)(x_4-x_5)\,,\qquad
  S_G=\{\bs x\in(\mathbb{C}^*)^5:\ x_2=x_3,\ x_4=x_5\}\,.
  \label{eq:Penta_smallmass_GR}
\end{equation}
The surface $S_G$ has codimension $c_G=2$, equal to the rank of the Hessian of $\mathcal{G}_G$, and $h_G=-a_0=-1$ gives $\kappa_G=h_G-p_G=1$. The first correction in \cref{eq:Penta_smallmass_rescaled} does not vanish on $S_G$ except at special points, so the pinch is simple, and \cref{cor:exponent} gives
\begin{equation}
  e_G=\bs u_G\cdot\bs\nu-\frac d2\,h_G+\frac12\,c_G\,\kappa_G
  =-|\bs\nu|+\frac d2+1\,,
\end{equation}
which for $\nu_j=j$ and $d=4-2\varepsilon$ is the value $-12-\varepsilon$ listed in \cref{tab:Penta_smallmass}, and $-2-\varepsilon$ for $\nu_j=1$.

We now determine whether this pinch region is hidden or pseudo-hidden. Since $\mathcal{G}_G$ contains no monomials from $\mathcal{U}$, we have $\mathcal{U}_G=0$, and the test of \cref{sec:Utest} is inconclusive. Since we know $S_G$ explicitly from \cref{eq:Penta_smallmass_GR} and it is clearly affine, the test of \cref{sec:planar-landau-sols} is not needed here. For $d=4$, $s=1$, and
$\bs\nu=(\frac{22}{7},\frac{34}{11},\frac{40}{13},\frac{52}{17},\frac{58}{19})$, the critical point sits at
\begin{equation}
   \bs{\sigma^*}\approx(-1.18,\,0.353,\,0.353,\,0.349,\,0.349)\in S_G \,.
\end{equation}
Since $S_G$ is irreducible, we have $S^*_G=S_G$. The surface passes through the positive orthant, as demonstrated explicitly by the point $(1,1,1,1,1)\in S^*_G\cap\mathbb{R}^5_{>0}$. Therefore $S^*_G\cap\mathbb{R}^5_{>0}\neq\emptyset$, and the region is hidden.

We also verify the rescaling symmetry argument from \cref{sec:landau-sols-from-rescaling}. Since $\mathcal{G}_G$ is independent of $x_1$, we can flip the sign of $\sigma_1^*\approx-1.18$, the only negative component of $\bs{\sigma^*}$, and so map $\bs{\sigma^*}$ to a point in $\mathbb{R}^5_{>0}$. This new point still lies on $S^*_G$, so we again find that the region is hidden.

\paragraph{Unregulated critical points.}
It is instructive to compare with the unregulated critical points of \cref{sec:unregulated}. Solving \cref{eq:sector_critical_points} for each restricted polynomial $\G_S$ gives the nine points of \cref{tab:Penta_smallmass_unreg}, in agreement with the regulated count.

\begin{table}[!ht]
\centering
\begin{tabular}{lclc}
\hline
Sector $S$ & $|\mathcal C_S|$ & \multicolumn{1}{c}{$(a_0;\boldsymbol a_S)$} & Type \\
\hline
$\{2,4\},\{2,5\},\{3,4\},\{3,5\}$         & 1 each & $\scalingvector{0}{0,0}$    & Exp. \\
$\{1\}$                                   & 1      & $\scalingvector{1}{-1}$     & Exp. \\
$\{1,2,4\},\{1,2,5\},\{1,3,4\},\{1,3,5\}$ & 1 each & $\scalingvector{1}{-1,0,0}$ & Exp. \\
$\{1,2,3,4,5\}$                           & 0      & \multicolumn{1}{c}{--} & --   \\
\hline
\end{tabular}
\caption{Unregulated critical points of the pentagon in the small-mass limit, \cref{eq:Penta_smallmass_G}, obtained from \cref{eq:sector_critical_points} sector by sector. Here $\boldsymbol a_S$ lists
the exponents of the coordinates in $S$ only. All other sectors have
$\mathcal C_S=\emptyset$. The type is attributed as in \cref{tab:triangle}.}
\label{tab:Penta_smallmass_unreg}
\end{table}

None of these points has \textit{unexpected} scaling. In particular, $\mathcal C_S$ is empty for the top sector: all solutions of $\partial_i\mathcal G=0$ there lie on the Glauber pinch $x_2=x_3$, $x_4=x_5$, where $\mathcal G=0$. Hence the top sector has no master integral, and by the conjecture of \cref{sec:unregulated} the master integrals exhibit only facet regions. This is an explicit instance of the situation described in \cref{sec:unregulated}: the facet contributions of the master integrals, combined with the reduction coefficients, reproduce the Glauber region of the pentagon.

Note that the exponents $\bs a_S$ do not match the region
vectors of \cref{tab:Penta_smallmass}. In the sectors
$\{1,i,j\}$, for example, only $x_1$ scales with $\lambda$,
whereas each of the regions $c_1$, $c_2$ and $G$ involves
further rescaled parameters. For $\bs\nu=0$ only the type
of scaling is meaningful, not the vector itself, as
discussed in \cref{sec:unregulated}.

The Glauber region is absent at $\bs\nu=0$ because the
pentagon is reducible in these kinematics: without a master
integral in the top sector, there is no unregulated critical
point in that sector that could carry its scaling. The same
holds for the crown in the Regge limit, see
\cref{sec:crown-regge}. For irreducible graphs, such as the
fish, hidden regions can also be visible at $\bs\nu=0$.
 
\subsubsection{Soft-collinear limit}

Next we consider the massless pentagon of \cref{fig:Pentagon} with an off-shell leg $p_5$, studied in \cite{Becher:2025, Ma:2025emu}.
The kinematics are
\begin{equation} \label{eq:penta_softcoll_kinematics}
p_1^2=p_2^2=p_3^2=p_4^2=0\,,\qquad p_5^2=s\,,\qquad
p_1\cdot p_3\sim\lambda^2 s\,,\qquad p_2^\mu\sim\lambda\sqrt s\,,
\end{equation}
where $p_3+p_4=p_1+p_2+p_5$. That is, $p_1$ and $p_3$ are collinear, $p_2$ is
soft, and $p_4$ and $p_5$ carry the hard scale. Writing $s_{ij}=2 p_i \cdot p_j$ and eliminating $s_{34}=s+s_{13}+s_{14}+s_{23}+s_{24}-s_{12}$ by momentum conservation, we find that the remaining invariants scale as
\begin{equation}\label{eq:pentagon3b_invariants}
s_{13}\sim\lambda^2 s\,,\qquad
s_{12}\sim s_{23}\sim s_{24}\sim\lambda\, s\,,\qquad
s_{14}\sim s\,,
\end{equation}
such that $\bs{s}=(s_{13},s_{12},s_{23},s_{24},s_{14},s)$ and
$\bs{w}=(2,1,1,1,0,0)$. In the physical region all $s_{ij}>0$ and $s>0$.
Since $p_1$ and $p_3$ are collinear, $p_3\simeq z\,p_1$ implies $s_{23}\simeq z\,s_{12}$ and $s+s_{14}\simeq z\,s_{14}$, so that at leading power the invariants satisfy
\begin{equation}\label{eq:penta_softcoll_constraint}
  s\,s_{12}=s_{14}\,(s_{23}-s_{12})\,.
\end{equation}
The Lee--Pomeransky polynomial is
\begin{equation} \label{eq:Penta_softcoll_G}
\begin{aligned}
 \mathcal{G}(\bs x, \lambda^{\bs{w}}\bs s) ={}& x_1+x_2+x_3+x_4+x_5 + s_{14}\,x_2x_4 - s\,x_3x_4\\
  &+\lambda\big(s_{24}\,x_1x_4 - s_{12}\,x_2x_5 + (s_{24}-s_{12})\,x_2x_4
     + (s_{23}-s_{12})\,x_3x_5\big)\\
  &+\lambda^2 s_{13}\,(x_1x_3+x_3x_5)\,.
\end{aligned}
\end{equation}

We find thirteen regulated critical points with seven distinct scalings, listed in \cref{tab:Penta_softcoll_criticalpoints}.

\begin{table}[!ht]
\centering
\begin{tabular}{ccc||cc}
\hline
\multirow{2}{*}{Scaling $(a_0;\boldsymbol{a})$} & Number & \multirow{2}{*}{Type} & \multirow{2}{*}{Region} & \multirow{2}{*}{$e_R$} \\
 & of points & & & \\
\hline
$\scalingvector{0}{0,0,0,0,0}$       & 2 & Exp.   & Hard                       & $0$ \\
$\scalingvector{1}{-1,-1,-1,0,-1}$   & 2 & Exp.   & Facet ($hc$)               & $-9-\varepsilon$ \\
$\scalingvector{1}{-1,0,0,-1,-1}$    & 1 & Exp.   & Facet ($\overline{hc}$)    & $-8-\varepsilon$ \\
$\scalingvector{2}{-2,-2,-2,0,-1}$   & 2 & Exp.   & Facet ($c$)                & $-13-2\varepsilon$ \\
$\scalingvector{2}{-2,-1,-1,-1,-2}$  & 1 & Exp.   & Facet ($s$)                & $-17-2\varepsilon$ \\
$\scalingvector{3}{-3,-2,-2,-1,-2}$  & 1 & Exp.   & Facet ($sc$)               & $-21-3\varepsilon$ \\
$\scalingvector{2}{-2,-2,-2,-1,-2}$  & 4 & Unexp. & Hidden ($G$)               & $-21-2\varepsilon$ \\
\hline
\end{tabular}
\caption{Regulated critical points of the pentagon in the soft-collinear limit,
\cref{eq:Penta_softcoll_G}, grouped by scaling. The notation is as in \cref{tab:triangle}.}
\label{tab:Penta_softcoll_criticalpoints}
\end{table}

We compare these results to the Newton polytope method. The polytope has six lower facets~\cite{Becher:2025}: the hard region, a hard-collinear ($hc$) and a collinear ($c$) region along the direction of $p_1$ and $p_3$, a hard-collinear region along $p_4$ ($\overline{hc}$), a soft ($s$) and a soft-collinear ($sc$) region. In Euclidean kinematics, where all coefficients of $\G$ are positive, these are the only regions. In physical kinematics, as considered here, a hidden Glauber region ($G$) arises in addition, as identified by \cite{Becher:2025,Ma:2025emu}. The region vectors are in one-to-one correspondence with the critical point scalings in \cref{tab:Penta_softcoll_criticalpoints}, in agreement with \cref{prop:asym,def:hiddenRegion}.

The two bounded points of $\G_0$ identify the hard region, while the seven escaping points with expected scaling identify the remaining facet regions. The last four points share the \textit{unexpected} scaling $a_0=2<3$, as the $\mathcal{O}(\lambda^{-3})$ terms of $\G$ cancel on the pinch, as noted in \cite{Ma:2025emu}. They identify a pinch region with $\bs u_G=\bs a=(-2,-2,-2,-1,-2)$. Rescaling $\bs x\to\lambda^{\bs u_G}\bs x$ in \cref{eq:Penta_softcoll_G} and using \cref{eq:penta_softcoll_constraint} gives $p_G=-3$ and
\begin{equation}
\begin{aligned}
  \mathcal{G}_G&=\frac{1}{s_{14}}\,(s_{14}\,x_2-s\,x_3)(s_{14}\,x_4-s_{12}\,x_5)\,,\\
  S_G&=\{\bs x\in(\mathbb{C}^*)^5:\ s_{14}\,x_2=s\,x_3,\ s_{14}\,x_4=s_{12}\,x_5\}\,.
\end{aligned}
\label{eq:Penta_softcoll_GR}
\end{equation}
Note that $\mathcal{G}_G$ only factorises because of \cref{eq:penta_softcoll_constraint}; for generic values of the invariants there would be no pinch. The surface $S_G$ has codimension $c_G=2$, equal to the rank of the Hessian of $\mathcal{G}_G$, and $h_G=-a_0=-2$ gives $\kappa_G=h_G-p_G=1$. The first correction to $\mathcal{G}_G$,
\begin{equation}
  x_1+x_2+x_3+x_5+s_{24}\,x_1x_4+(s_{24}-s_{12})\,x_2x_4+s_{13}\,x_3(x_1+x_5)\,,
\end{equation}
does not vanish on $S_G$ except at special points, so the pinch is simple, and \cref{cor:exponent} gives
\begin{equation}
  e_G=\bs u_G\cdot\bs\nu-\frac d2\,h_G+\frac12\,c_G\,\kappa_G
  =-2|\bs\nu|+\nu_4+d+1\,,
\end{equation}
which for $\nu_j=j$ and $d=4-2\varepsilon$ is the value $-21-2\varepsilon$ listed in \cref{tab:Penta_softcoll_criticalpoints}, and $-4-2\varepsilon$ for $\nu_j=1$.

We now determine whether this pinch region is hidden or pseudo-hidden. Since $\mathcal{G}_G$ contains no monomials from $\mathcal{U}$, we have $\mathcal{U}_G=0$, and the test of \cref{sec:Utest} is inconclusive. The surface $S_G$ is irreducible, so all four critical points lie on the unique Landau component, $S_G^*=S_G$, and
it is sufficient to consider one of them. For
$\bs\nu=(\frac{22}{7},\frac{34}{11},\frac{40}{13},\frac{52}{17},\frac{58}{19})$, $d=4$ and
$s_{12}=s_{13}=s_{14}=1$, $s_{23}=3$, $s_{24}=s=2$, values that satisfy \cref{eq:penta_softcoll_constraint}, one of the critical points sits at
\begin{equation}
   \bs{\sigma^*}\approx(-0.251,\,-0.914,\,-0.457,\,-2.57,\,-2.57)\in S_G^* \,.
\end{equation}
This component passes through the positive orthant, as
demonstrated explicitly by the point
$(1,2,1,1,1)\in S_G^*\cap\mathbb{R}^5_{>0}$. Therefore
$S_G^*\cap\mathbb{R}^5_{>0}\neq\emptyset$, and the region
is hidden. By \cref{eq:Penta_softcoll_GR}, the same holds
in the whole physical region, where $s$, $s_{12}$ and
$s_{14}$ are positive.

We also verify the rescaling symmetry argument from \cref{sec:landau-sols-from-rescaling}. Since $\mathcal{G}_G$ is homogeneous of degree two, it is covariant under the simultaneous rescaling of all variables. In particular we can flip the sign of all of them simultaneously. As all components of $\bs{\sigma^*}$ are negative, this maps $\bs{\sigma^*}$ to a point in $\mathbb{R}^5_{>0}$. This new point still lies on $S^*_G$, so we again find that the region is hidden.
\paragraph{Unregulated critical points.}
In contrast to the small-mass limit of
\cref{sec:pentagon_smallmass}, the pentagon is irreducible
in these kinematics. Solving \cref{eq:sector_critical_points}
sector by sector again gives as many points as in the
regulated case (thirteen), one of which lies in the top
sector. It has the \textit{unexpected} scaling
$(2;-2,-2,-2,-1,-2)$ of the Glauber region, which is
therefore visible also at $\bs\nu=0$.

\subsection{The Aquarium}

\begin{figure}[ht]
    \centering
    \includegraphics[width=0.3\linewidth]{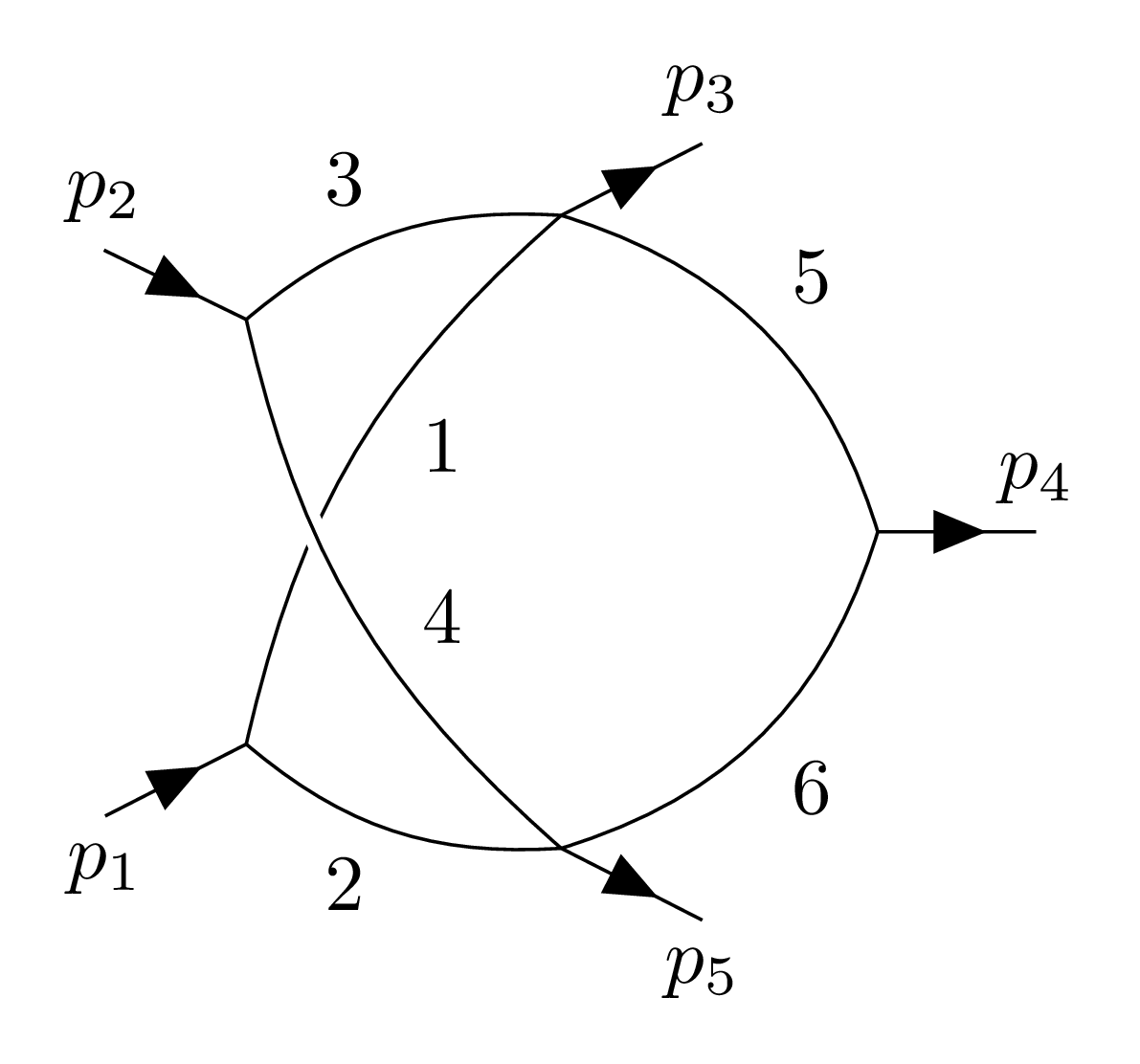}
    \caption{The non-planar two-loop five-point diagram (the fish).}
    \label{fig:fish}
\end{figure}

We now consider the non-planar two-loop five-point topology, seen in \cref{fig:fish}. Following \cite{Gardi:2026mcx}, we will call it the fish, but it is also known as the non-planar double box. The kinematic setup and the Lee--Pomeransky polynomials for each expansion considered can be found in the ancillary file provided with our GitHub repository~\githubrepo.

\subsubsection{Spacelike-collinear limit}
First we consider the spacelike-collinear limit, which was studied in \cite{Henn:2024} for two-loop amplitudes, and for this integral using the method of regions in \cite{Gradi:2026_SC, Gardi:2026mcx}.
We find thirteen regulated critical points with three distinct scalings, listed in \cref{tab:Fish_SC_criticalpoints}.

\begin{table}[!ht]
\centering
\begin{tabular}{ccc||cc}
\hline
\multirow{2}{*}{Scaling $(a_0;\boldsymbol{a})$} & Number & \multirow{2}{*}{Type} & \multirow{2}{*}{Region} & \multirow{2}{*}{$e_R$} \\
 & of points & & & \\
\hline
$\scalingvector{0}{0,0,0,0,0,0}$        & 9 & Exp.   & Hard          & $0$ \\
$\scalingvector{4}{-2,0,-2,-2,-2,0}$    & 2 & Exp.   & Facet ($c$)   & $-18-4\varepsilon$ \\
$\scalingvector{4}{-2,-1,-2,-2,-2,-1}$  & 2 & Unexp. & Hidden ($G$)  & $-25-4\varepsilon$ \\
\hline
\end{tabular}
\caption{Regulated critical points of the fish in the spacelike-collinear limit, grouped by
scaling. The notation is as in \cref{tab:triangle}.}
\label{tab:Fish_SC_criticalpoints}
\end{table}

We compare our critical point scalings with the Newton polytope, which finds two facet regions: a hard and a collinear one. Apart from these, a hidden region is known to contribute, with one soft and one Glauber loop. It was found in \cite{Gradi:2026_SC} and is also discussed in \cite{Gardi:2026mcx}. The region vectors given there agree precisely with the critical point scalings in \cref{tab:Fish_SC_criticalpoints}, in agreement with \cref{prop:asym,def:hiddenRegion}.

The nine bounded points of $\G_0$ identify the hard region, and the two escaping points with expected scaling identify the collinear facet region. The remaining two points share the \textit{unexpected} scaling $a_0=4<5$, as the $\mathcal{O}(\lambda^{-5})$ terms cancel on the pinch, and identify a pinch region with $\bs u_G=\bs a=(-2,-1,-2,-2,-2,-1)$. The pinch is simple, with $c_G=2$ and $\kappa_G=1$, so that \cref{cor:exponent} gives
\begin{equation}
  e_G=-2|\bs\nu|+\nu_2+\nu_6+2d+1\,.
\end{equation}
For $\nu_j=j$ this is the value $-25-4\varepsilon$ listed in \cref{tab:Fish_SC_criticalpoints}, while for $\nu_j=1$ it is $-1-4\varepsilon$, in agreement with \cite{Gardi:2026mcx}.

We now determine whether this pinch region is hidden or pseudo-hidden, by checking whether $S^*_G$ intersects the positive orthant, as described in \cref{sec:alpha_pos}. Both critical points lie on the single irreducible Landau component $S_G^*$, so it is sufficient to discuss one of them. For $\bs\nu=\Big(\frac{22}{7},\frac{34}{11},\frac{40}{13},\frac{52}{17},\frac{58}{19},\frac{70}{23}\Big)$ and $d=4$, it sits at
\begin{equation}
   \bs{\sigma^*}\approx(-0.869,\,0.450,\,-0.297,\,-0.593,\,-0.898,\,1.16)\in S_G^* \,,
\end{equation}
with
\begin{equation}
   S^*_G=S_G=\{x_4=2x_3,\ 5x_2x_5=2x_1x_6\}\,.
\end{equation}
The second condition is quadratic, so $S^*_G$ is not affine and the test of
\cref{sec:planar-landau-sols} would not be conclusive. However, $S^*_G$ does contain points in the positive
orthant, for example $(5,2,1,2,1,1)$. Therefore
$S^*_G\cap\mathbb{R}^6_{>0}\neq\emptyset$, and the region is hidden. The rescaling
symmetry check of \cref{sec:landau-sols-from-rescaling} would lead to the same conclusion. For
conciseness, we only give an explicit positive point in the remaining examples.

\subsubsection{Near-planar limit} \label{sec:Examples_NP_fish}

Next we consider the fish in the near-planar limit of \cite{Gardi:2026mcx}, with legs $p_4$ and $p_5$ interchanged relative to \cref{fig:fish}. All invariants stay at wide angle while the momenta become coplanar.

We find thirteen regulated critical points with two distinct scalings, listed in \cref{tab:Fish_NP_criticalpoints}.

\begin{table}[!ht]
\centering
\begin{tabular}{ccc||cc}
\hline
\multirow{2}{*}{Scaling $(a_0;\boldsymbol{a})$} & Number & \multirow{2}{*}{Type} & \multirow{2}{*}{Region} & \multirow{2}{*}{$e_R$} \\
 & of points & & & \\
\hline
$\scalingvector{0}{0,0,0,0,0,0}$         & 12 & Exp.   & Hard        & $0$ \\
$\scalingvector{4}{-2,-2,-2,-2,-2,-2}$   & 1  & Unexp. & Hidden (HR) & $-31-4\varepsilon$ \\
\hline
\end{tabular}
\caption{Regulated critical points of the fish in the near-planar limit, grouped by scaling.
The notation is as in \cref{tab:triangle}.}
\label{tab:Fish_NP_criticalpoints}
\end{table}

The twelve bounded points of $\G_0$ identify the hard region, which is the only region found by the Newton polytope. The remaining point has \textit{unexpected} scaling, $a_0=4<6$, as the $\mathcal{O}(\lambda^{-6})$ terms of $\G$ cancel on the pinch, and identifies a pinch region with
$\bs u_{\rm HR}=\bs a=(-2,-2,-2,-2,-2,-2)$. This is
precisely the scaling of the hidden region found in
\cite{Gardi:2026mcx}. The pinch is simple, with
$c_{\rm HR}=3$. Since $\G$ depends on $\lambda$ only through
$\lambda^2$, the first correction is of relative order
$\lambda^2$, so that $\kappa_{\rm HR}=2$ and
\cref{cor:exponent} gives
\begin{equation}
  e_{\rm HR}=-2|\bs\nu|+2d+3\,,
\end{equation}
which for $\nu_j=1$ is $-1-4\varepsilon$, in agreement with \cite{Gardi:2026mcx}.

For $\bs\nu=(\frac{22}{7},\frac{34}{11},\frac{40}{13},\frac{52}{17},\frac{58}{19},\frac{70}{23})$ and $d=4$, the critical point sits at
\begin{equation}
   \bs{\sigma^*}\approx(-24.4,\,-6.38,\,-12.2,\,-19.2,\,-21.2,\,-10.6) \,,
\end{equation}
and lies on the single irreducible component
\begin{equation}
   S^*_{\rm HR}=\{11x_1=42x_2,\ 11x_3=7x_4,\ x_5=2x_6\}\,.
\end{equation}
This surface contains points in the positive orthant, for example $(42,11,7,11,2,1)$, so the region is hidden by \cref{sec:planar-landau-sols}.

\subsubsection{Fixed-transverse multi-Regge and near-planar limit}
\label{sec:fishMRK}
Next we consider fixed-transverse multi-Regge kinematics (MRK), where the external momenta become strongly ordered in rapidity while their transverse momenta stay fixed. Following \cite{Gardi:2026mcx}, we combine this with the near-planar limit of \cref{sec:Examples_NP_fish}, in which the momenta approach a common plane.

In this limit $s_{12}\sim\lambda^{-2}$. We therefore normalise $\F$ by the leading behaviour of $s_{12}$, so that, as in the other examples, the hard region sits at the origin. We find thirteen regulated critical points with ten distinct scalings, listed in \cref{tab:fish_MRK}. 
\begin{table}[!ht]
\centering
\begin{tabular}{ccc||cc}
\hline
\multirow{2}{*}{Scaling $(a_0;\boldsymbol{a})$} & Number & \multirow{2}{*}{Type} & \multirow{2}{*}{Region} & \multirow{2}{*}{$e_R$} \\
 & of points & & & \\
\hline
$\scalingvector{0}{0,0,0,0,0,0}$         & 2 & Exp.   & Hard          & $0$ \\
$\scalingvector{2}{-1,-1,0,-1,-1,-1}$    & 2 & Exp.   & Facet         & $-14-2\varepsilon$ \\
$\scalingvector{2}{0,-1,-1,-1,0,-1}$     & 1 & Exp.   & Facet         & $-11-2\varepsilon$ \\
$\scalingvector{4}{-2,-1,-1,-2,-2,-1}$   & 1 & Exp.   & Facet         & $-23-4\varepsilon$ \\
$\scalingvector{4}{-2,0,-2,-2,-2,0}$     & 1 & Exp.   & Facet         & $-18-4\varepsilon$ \\
$\scalingvector{4}{-1,-2,-1,-2,-1,-2}$   & 1 & Exp.   & Facet         & $-25-4\varepsilon$ \\
$\scalingvector{8}{-4,-4,-3,-4,-4,-4}$   & 1 & Unexp. & Hidden (HR1)  & $-61-8\varepsilon$ \\
$\scalingvector{4}{-2,-2,-1,-2,-2,-2}$   & 2 & Unexp. & Hidden (HR2) & $-30-4\varepsilon$ \\
$\scalingvector{-4}{0,0,2,2,0,0}$        & 1 & Unexp. & Pseudo-hidden & -- \\
$\scalingvector{0}{-1,-1,1,0,-1,-1}$     & 1 & Unexp. & Pseudo-hidden & -- \\
\hline
\end{tabular}
\caption{Regulated critical points of the fish in the combined fixed-transverse MRK and
near-planar limit, grouped by scaling. The notation is as in \cref{tab:triangle}. The
exponents refer to the normalised $\G$. Pseudo-hidden regions do not
contribute to the expansion, so no exponent is given for them. }
\label{tab:fish_MRK}
\end{table}

The points with expected scaling reproduce the hard region and the five further lower facets of the Newton polytope. The remaining scalings are \textit{unexpected}. Their critical points, leading polynomials and Landau components are given in \cref{tab:fish_MRK_landau}. Note that we follow different normalisation conventions from \cite{Gardi:2026mcx}, so its region vector $(-2,-2,-1,-2,-2,-2)$ corresponds to our HR1 with scaling $(-4,-4,-3,-4,-4,-4)$, and it is only by coincidence that it agrees numerically with HR2, which in the convention of \cite{Gardi:2026mcx} reads $(0,0,1,0,0,0)$.

\begin{table}[H]
\centering
\small
\renewcommand{\arraystretch}{1.2}
\begin{tabular*}{\linewidth}{@{\extracolsep{\fill}}c@{}c@{}c@{}}
\hline
$\bs{\sigma^*}$ & $\mathcal{G}_R$ & Landau component \\
\hline
$(-69.2,\,-34.6,\,-35.4,\,-106,\,-71.5,\,-35.8)$ & $(x_3-\frac13x_4)(x_2x_5-x_1x_6)$ & $\{x_4=3x_3,\ x_2x_5=x_1x_6\}$ \\
\hline
$(1.45,\,-7.88,\,-2.19,\,-6.58,\,1.50,\,-8.15)$  & \multirow{2}{*}{$(x_3-\frac13x_4)(x_2x_5-x_1x_6)$} & \multirow{2}{*}{$\{x_4=3x_3,\ x_2x_5=x_1x_6\}$} \\
$(-30.0,\,2.74,\,-9.29,\,-27.9,\,-31.0,\,2.83)$  & & \\
\hline
$(1.53,\,-1.53,\,-4.02,\,0.910,\,-1.56,\,1.56)$  & $(x_1+x_2)(x_5+x_6)$ & $\{x_1+x_2=0,\ x_5+x_6=0\}$ \\
\hline
$(-4.83,\,4.83,\,2.36,\,-31.1,\,4.91,\,-4.91)$   & $(x_1+x_2)(x_5+x_6)$ & $\{x_1+x_2=0,\ x_5+x_6=0\}$ \\
\hline
\end{tabular*}
\caption{Pinch regions of the fish in the combined fixed-transverse MRK and near-planar limit, in the order of \cref{tab:fish_MRK}. Here $\bs{\sigma^*}$ is evaluated at $\bs\nu=(\frac{22}{7},\frac{34}{11},\frac{40}{13},\frac{52}{17},\frac{58}{19},\frac{70}{23})$ and $d=4$.}
\label{tab:fish_MRK_landau}
\end{table}

The scaling with $a_0=8<11$ identifies HR1, the hidden
region found in \cite{Gardi:2026mcx}. Both the region
vector and the exponent agree, after accounting for the
normalisation of $\F$, which shifts all entries of the
region vector by $2$ and the exponent by $2(|\bs\nu|-d)$.
This region is nested, since the corrections to
$\G_{\rm HR1}$ restrict the pinch further to
$\{x_1=2x_2,\ x_4=3x_3,\ x_5=2x_6\}$, and
\cref{prop:exponent} gives
\begin{equation}
  e_{\rm HR1}=-4|\bs\nu|+\nu_3+4d+4\,.
\end{equation}
The scaling with $a_0=4<5$ identifies a second pinch region HR2, which to our knowledge has not been found before. It is
simple, with $c_{\rm HR2}=2$ and $\kappa_{\rm HR2}=1$, and
\cref{cor:exponent} gives
\begin{equation}
  e_{\rm HR2}=-2|\bs\nu|+\nu_3+2d+1\,.
\end{equation}
The region HR2 is hidden, since $S_{\rm HR2}$ (which can be read off from \cref{tab:fish_MRK_landau}) contains points in the
positive orthant, for example $(1,1,1,3,1,1)$. The region HR1 contains
a second, nested pinch. The smaller pinch surface
$\{x_1=2x_2,\ x_4=3x_3,\ x_5=2x_6\}$ also intersects the
positive orthant, for example at $(2,1,1,3,2,1)$. We
therefore expect HR1 to be hidden as well. For the last two
scalings, the polynomials $\G_R$ in
\cref{tab:fish_MRK_landau} consist of monomials of
$\mathcal{U}$ only, so these regions are pseudo-hidden by
\cref{sec:Utest}.

\subsubsection{Central-soft limit}
\label{sec:fishCS}

Finally, we consider the fish in the central-soft
rapidity-ordered limit of \cite{Gardi:2026mcx}, in which the
rapidity gaps on both sides of $p_4$ become large while
$p_4$ becomes soft. The leg ordering is the same as in
\cref{sec:Examples_NP_fish}. As in the previous example,
$\F$ is normalised by the leading behaviour of $s_{12}$. We
find thirteen regulated critical points with ten distinct
scalings, listed in \cref{tab:fishCS}.

\begin{table}[!ht]
\centering
\begin{tabular}{ccc||cc}
\hline
\multirow{2}{*}{Scaling $(a_0;\boldsymbol{a})$}
 & Number & \multirow{2}{*}{Type}
 & \multirow{2}{*}{Region} & \multirow{2}{*}{$e_R$} \\
 & of points & & & \\
\hline
$\scalingvector{0}{0,0,0,0,0,0}$
 & 2 & Exp. & Hard & $0$ \\
$\scalingvector{6}{-3,-3,0,-3,-3,-3}$
 & 2 & Exp. & Facet & $-42-6\varepsilon$ \\
$\scalingvector{6}{0,-3,-3,-3,0,-3}$
 & 1 & Exp. & Facet & $-33-6\varepsilon$ \\
$\scalingvector{8}{-4,-3,-1,-4,-4,-3}$
 & 1 & Exp. & Facet & $-51-8\varepsilon$ \\
$\scalingvector{8}{-4,0,-4,-4,-4,0}$
 & 1 & Exp. & Facet & $-36-8\varepsilon$ \\
$\scalingvector{12}{-3,-6,-3,-6,-3,-6}$
 & 1 & Exp. & Facet & $-75-12\varepsilon$ \\
$\scalingvector{8}{-4,-4,-1,-4,-4,-4}$
 & 1 & Unexp. & Hidden (HR1) & $-58-8\varepsilon$ \\
$\scalingvector{12}{-5,-6,-3,-6,-5,-6}$
 & 2 & Unexp. & Hidden (HR2) & $-85-12\varepsilon$ \\
$\scalingvector{4}{-3,-3,1,-2,-3,-3}$
 & 1 & Unexp. & Pseudo-hidden & -- \\
$\scalingvector{-8}{0,0,4,4,0,0}$
 & 1 & Unexp. & Pseudo-hidden & -- \\
\hline
\end{tabular}
\caption{Regulated critical points of the fish in the
central-soft rapidity-ordered limit, grouped by scaling. The
notation is as in \cref{tab:triangle}. The exponents refer to
the normalised $\G$. As before, pseudo-hidden regions do not
contribute to the expansion, so no exponent is given for
them.}
\label{tab:fishCS}
\end{table}

The points with expected scaling reproduce the hard region
and the five further lower facets of the Newton polytope. The
remaining scalings are \textit{unexpected}. Their critical
points, leading polynomials and Landau components are given
in \cref{tab:fishCS_landau}.

\begin{table}[!ht]
\centering
\small
\renewcommand{\arraystretch}{1.2}
\begin{tabular*}{\linewidth}
  {@{\extracolsep{\fill}}c@{}c@{}c@{}}
\hline
$\bs{\sigma^*}$ & $\mathcal{G}_R$ & Landau component \\
\hline
$(-15.0,\,4.04,\,-5.59,\,-11.2,\,-15.5,\,4.17)$
 & $(x_3-\frac12x_4)(x_2x_5-x_1x_6)$
 & $\{x_4=2x_3,\ x_2x_5=x_1x_6\}$ \\
\hline
$(-23.5,\,-19.8,\,-10.1,\,-20.3,\,-24.3,\,-20.5)$
 & \multirow{2}{*}{$(x_3-\frac12x_4)(x_2x_5-x_1x_6)$}
 & \multirow{2}{*}{$\{x_4=2x_3,\ x_2x_5=x_1x_6\}$} \\
$(3.01,\,-6.55,\,-3.35,\,-6.71,\,3.11,\,-6.77)$
 & & \\
\hline
$(-3.22,\,3.22,\,0.393,\,-3.45,\,3.27,\,-3.27)$
 & $(x_1+x_2)(x_5+x_6)$
 & $\{x_1+x_2=0,\ x_5+x_6=0\}$ \\
\hline
$(1.53,\,-1.53,\,-1.01,\,0.228,\,-1.56,\,1.56)$
 & $(x_1+x_2)(x_5+x_6)$
 & $\{x_1+x_2=0,\ x_5+x_6=0\}$ \\
\hline
\end{tabular*}
\caption{Pinch regions of the fish in the central-soft limit,
in the order of \cref{tab:fishCS}. Here $\bs{\sigma^*}$ is
evaluated at $\bs\nu=(\frac{22}{7},\frac{34}{11},
\frac{40}{13},\frac{52}{17},\frac{58}{19},\frac{70}{23})$
and $d=4$.}
\label{tab:fishCS_landau}
\end{table}

The scaling with $a_0=8<9$ identifies HR1, the hidden region
found in \cite{Gardi:2026mcx}. It is simple, with
$c_{\rm HR1}=2$ and $\kappa_{\rm HR1}=1$, and
\cref{cor:exponent} gives
\begin{equation}
  e_{\rm HR1}=-4|\bs\nu|+3\nu_3+4d+1\,.
\end{equation}
For $\nu_j=1$ this is $-4-8\varepsilon$, in agreement with
\cite{Gardi:2026mcx}.

The scaling with $a_0=12<14$ identifies a second pinch
region, HR2, which to our knowledge has not been found
before. It is also simple, with $c_{\rm HR2}=2$ and
$\kappa_{\rm HR2}=2$, and \cref{cor:exponent} gives
\begin{equation}
  e_{\rm HR2}=-6|\bs\nu|+\nu_1+3\nu_3+\nu_5+6d+2\,.
\end{equation}

Both regions are hidden, since their common Landau component
contains points in the positive orthant, for example
$(1,1,1,2,1,1)$. For the last two scalings, the polynomials
$\G_R$ in \cref{tab:fishCS_landau} consist of monomials of
$\mathcal{U}$ only, so these regions are pseudo-hidden by
\cref{sec:Utest}.

\subsection{Crowns}
\label{sec:crowns}
\begin{figure}[ht]
    \centering
    \includegraphics[width=0.35\linewidth]{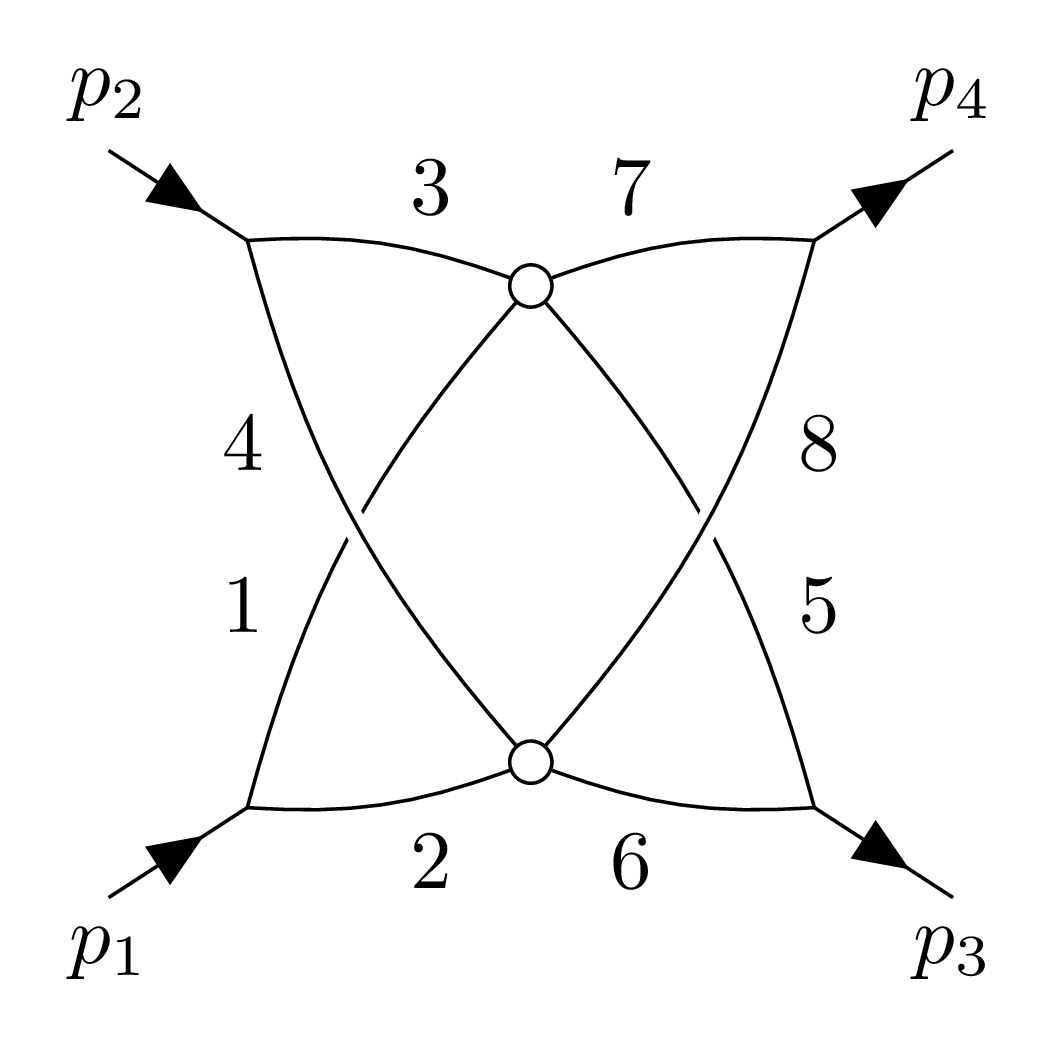}
    \caption{The three-loop crown. The open circles mark the two four-point vertices; the lines cross without interacting elsewhere. The labels are as in \cite{Gardi:2024axt}, shifted by one.}
    \label{fig:crown}
\end{figure}
As a last example we consider the three-loop crown, the
massless four-point graph shown in \cref{fig:crown}, with
$p_1+p_2=p_3+p_4$, $s_{12}=(p_1+p_2)^2$ and
$s_{13}=(p_1-p_3)^2$. Its hidden regions were first
identified in \cite{Gardi:2024axt}, see also
\cite{Jones:2024mfg}, by dissecting the integration domain,
and were recovered with the Hidden Region Finder in
\cite{Gardi:2026mcx}. Following these works, we consider two
limits: the Regge limit, with a hidden Glauber region, and
the wide-angle limit with one leg off shell, with a hidden
Landshoff region. As for the fish, the kinematic setup and
the Lee--Pomeransky polynomial for each limit can be found
in the ancillary file provided with our GitHub
repository~\githubrepo.
\subsubsection{Regge limit}
\label{sec:crown-regge}
In the Regge limit all legs are on shell and
$-s_{13}/s_{12}\sim\lambda$. This limit was studied in
\cite{Gardi:2024axt,Jones:2024mfg,Gardi:2026mcx}. We find 18
regulated critical points with eight distinct scalings,
listed in \cref{tab:crown-regge}.

\begin{table}[!ht]
\centering
\begin{tabular}{ccc||cc}
\hline
\multirow{2}{*}{Scaling $(a_0;\boldsymbol{a})$}
 & Number & \multirow{2}{*}{Type}
 & \multirow{2}{*}{Region} & \multirow{2}{*}{$e_R$} \\
 & of points & & & \\
\hline
$\scalingvector{0}{0,0,0,0,0,0,0,0}$
 & 4 & Exp. & Hard & $0$ \\
$\scalingvector{3}{-1,-1,-1,0,-1,-1,-1,0}$
 & 2 & Exp. & Facet & $-18-3\varepsilon$ \\
$\scalingvector{3}{-1,-1,0,-1,-1,-1,0,-1}$
 & 2 & Exp. & Facet & $-20-3\varepsilon$ \\
$\scalingvector{3}{-1,0,-1,-1,-1,0,-1,-1}$
 & 2 & Exp. & Facet & $-22-3\varepsilon$ \\
$\scalingvector{3}{0,-1,-1,-1,0,-1,-1,-1}$
 & 2 & Exp. & Facet & $-24-3\varepsilon$ \\
$\scalingvector{3}{-1,-1,-1,-1,-1,-1,-1,-1}$
 & 2 & Unexp. & Hidden ($G$) & $-29-3\varepsilon$ \\
$\scalingvector{-3}{1,1,0,0,1,1,0,0}$
 & 2 & Unexp. & Pseudo-hidden & -- \\
$\scalingvector{-3}{0,0,1,1,0,0,1,1}$
 & 2 & Unexp. & Pseudo-hidden & -- \\
\hline
\end{tabular}
\caption{Regulated critical points of the crown in the Regge
limit, grouped by scaling. The notation is as in
\cref{tab:triangle}, and, as before, pseudo-hidden regions do
not contribute to the expansion, so no exponent is given for
them.}
\label{tab:crown-regge}
\end{table}

The points with expected scaling reproduce the hard region
and the four further facet regions of the Newton polytope.
The remaining scalings are \textit{unexpected}. Their
critical points, leading polynomials and Landau components
are given in \cref{tab:crown-regge-landau}.

\begin{table}[H]
\centering
\begin{tabular}{ccc}
\hline
$\bs{\sigma^*}$ & $\mathcal{G}_R$ & Landau component \\
\hline
$(-2.02,\,0.534,\,0.543,\,-2.06,$
 & \multirow{4}{*}{$(x_1x_6-x_2x_5)(x_4x_7-x_3x_8)$}
 & \multirow{4}{*}{$\begin{array}{c}
   \{x_1x_6=x_2x_5,\\ x_3x_8=x_4x_7\}\end{array}$} \\
$-2.09,\,0.552,\,0.552,\,-2.10)$ & & \\
$(0.537,\,-2.01,\,-2.05,\,0.541,$ & & \\
$0.555,\,-2.08,\,-2.09,\,0.550)$ & & \\
\hline
$(0.605,\,-3.50,\,-2.14,\,2.14,$
 & \multirow{4}{*}{$\begin{array}{c}
   (x_3+x_4)(x_7+x_8)\\
   \times(x_1+x_2+x_5+x_6)\end{array}$}
 & \multirow{4}{*}{$\begin{array}{c}
   \{x_3+x_4=0,\\ x_7+x_8=0\}\end{array}$} \\
$-3.60,\,0.604,\,2.16,\,-2.16)$ & & \\
$(-3.51,\,0.598,\,2.14,\,-2.14,$ & & \\
$0.607,\,-3.62,\,-2.17,\,2.17)$ & & \\
\hline
$(2.09,\,-2.09,\,-3.64,\,0.614,$
 & \multirow{4}{*}{$\begin{array}{c}
   (x_1+x_2)(x_5+x_6)\\
   \times(x_3+x_4+x_7+x_8)\end{array}$}
 & \multirow{4}{*}{$\begin{array}{c}
   \{x_1+x_2=0,\\ x_5+x_6=0\}\end{array}$} \\
$-2.14,\,2.14,\,0.618,\,-3.69)$ & & \\
$(-2.09,\,2.09,\,0.617,\,-3.63,$ & & \\
$2.14,\,-2.14,\,-3.69,\,0.618)$ & & \\
\hline
\end{tabular}
\caption{Pinch regions of the crown in the Regge limit, in
the order of \cref{tab:crown-regge}. Here $\bs{\sigma^*}$ and
$\mathcal{G}_R$ are evaluated at $\bs\nu=(\frac{22}{7},
\frac{34}{11},\frac{40}{13},\frac{52}{17},\frac{58}{19},
\frac{70}{23},\frac{88}{29},\frac{94}{31})$, $d=4$ and
$s_{12}=1$. For the pseudo-hidden points $S_R$ has three
irreducible components; the one containing $\bs{\sigma^*}$ is
shown.}
\label{tab:crown-regge-landau}
\end{table}

The scaling with $a_0=3<4$ is that of the known Glauber
region \cite{Gardi:2024axt,Jones:2024mfg,Gardi:2026mcx}. The
pinch is simple, with $c_G=2$ and $\kappa_G=1$, so that
\cref{cor:exponent} gives
\begin{equation}
  e_G=-|\bs\nu|+\frac{3d}{2}+1\,.
\end{equation}

We now determine whether these pinch regions are hidden or
pseudo-hidden. For the Glauber region, $S_G$ is irreducible,
so both critical points lie on
\begin{equation}
  S_G^*=S_G=\{x_1x_6=x_2x_5,\ x_3x_8=x_4x_7\}\,.
\end{equation}
It contains points in the positive orthant, for example
$x_1=\dots=x_8=1$. Therefore
$S_G^*\cap\mathbb{R}^8_{>0}\neq\emptyset$, and the region is
hidden. For the last two scalings, the polynomials $\G_R$ in
\cref{tab:crown-regge-landau} consist of monomials of
$\mathcal{U}$ only, so these regions are pseudo-hidden by
\cref{sec:Utest}.

At $\bs\nu=0$ the top sector of the crown has no critical
point in this limit, so the Glauber region is not visible
there, as for the pentagon in \cref{sec:pentagon_smallmass}.

\subsubsection{Wide-angle limit with one leg off shell}
\label{sec:crown-wideangle}
Next we consider the wide-angle limit studied in
\cite{Gardi:2024axt,Jones:2024mfg}, where we keep $s_{12}$
and $s_{13}$ fixed and take one leg slightly off shell,
$p_1^2/s_{12}\sim\lambda$ and $p_2^2=p_3^2=p_4^2=0$. We find
45 regulated critical points with seven distinct scalings,
listed in \cref{tab:crown-wideangle}.

\begin{table}[!ht]
\centering
\begin{tabular}{ccc||cc}
\hline
\multirow{2}{*}{Scaling $(a_0;\boldsymbol{a})$}
 & Number & \multirow{2}{*}{Type}
 & \multirow{2}{*}{Region} & \multirow{2}{*}{$e_R$} \\
 & of points & & & \\
\hline
$\scalingvector{0}{0,0,0,0,0,0,0,0}$
 & 18 & Exp. & Hard & $0$ \\
$\scalingvector{1}{-1,-1,0,0,0,0,0,0}$
 & 18 & Exp. & Facet & $-1-\varepsilon$ \\
$\scalingvector{3}{-1,-1,-1,0,-1,0,-1,0}$
 & 1 & Exp. & Facet & $-12-3\varepsilon$ \\
$\scalingvector{3}{-1,-1,0,-1,0,-1,0,-1}$
 & 1 & Exp. & Facet & $-15-3\varepsilon$ \\
$\scalingvector{6}{-2,-1,-2,-1,-2,-1,-2,-1}$
 & 3 & Exp. & Facet & $-40-6\varepsilon$ \\
$\scalingvector{6}{-1,-2,-1,-2,-1,-2,-1,-2}$
 & 3 & Exp. & Facet & $-44-6\varepsilon$ \\
$\scalingvector{3}{-1,-1,-1,-1,-1,-1,-1,-1}$
 & 1 & Unexp. & Hidden ($L$)
 & $-\tfrac{57}{2}-3\varepsilon$ \\
\hline
\end{tabular}
\caption{Regulated critical points of the crown at wide
angle with one off-shell leg, grouped by scaling. The
notation is as in \cref{tab:triangle}.}
\label{tab:crown-wideangle}
\end{table}

The points with expected scaling again reproduce the hard
and facet regions of the Newton polytope
\cite{Gardi:2022khw,Ma:2023hrt}. The single point with
\textit{unexpected} scaling, $a_0=3<4$, identifies the
Landshoff region \cite{Gardi:2024axt,Jones:2024mfg}. The
pinch is simple, with $c_L=3$ and $\kappa_L=1$, so that
\cref{cor:exponent} gives
\begin{equation}
  e_L=-|\bs\nu|+\frac{3d}{2}+\frac32\,.
\end{equation}

We now determine whether this pinch region is hidden or
pseudo-hidden. For $\bs\nu$ and $d$ as in
\cref{tab:crown-regge-landau}, $s_{12}=1$ and
$s_{13}=-\frac13$, the critical point sits at
\begin{equation}
  \bs{\sigma^*}\approx(2.23,\,2.26,\,-7.70,\,-7.80,\,
  -7.78,\,-7.88,\,-7.83,\,-7.93) \,,
\end{equation}
and lies on
\begin{equation}
  S_L^*=\Big\{\frac{x_1}{x_2}=\frac{x_3}{x_4}
  =\frac{x_5}{x_6}=\frac{x_7}{x_8}\Big\}\,.
\end{equation}
This component is irreducible and contains points in the
positive orthant, for example $x_1=\dots=x_8=1$. Therefore
$S_L^*\cap\mathbb{R}^8_{>0}\neq\emptyset$, and the region is
hidden.

In both limits the region vectors, and the exponents
evaluated at $\nu_j=1$, agree with those of
\cite{Gardi:2024axt,Jones:2024mfg,Gardi:2026mcx}. In
particular, the leading exponents at $\nu_j=1$ are those of
the hidden regions, $e_G=-1-3\varepsilon$ and
$e_L=-\frac12-3\varepsilon$.
\section{Discussion and Conclusions}\label{sec:conclusions}

In this work we established a new correspondence between the (regulated) critical points of Feynman integrals and the method of regions in the Lee--Pomeransky representation. The critical points are functions of the external kinematics and, in particular, are sensitive to the singularities of the integral. Our main result is a 1:1 correspondence between the different regions in the MoR, in some kinematic limit parameterised as $\lambda\to0$, and the classes of critical points that display similar behaviour in the same kinematic limit. For those regions which can be identified as facets of the Newton polytope we present a proof of this bijection. For the hidden regions (all those which the polytope cannot detect) our correspondence remains a conjecture for the moment, which we are, however, able to back with several strong arguments. 
For instance, we show that the critical points in the hidden class lie on the same Landau pinch surface which also controls the hidden regions. This identification also leads us to identify a set of critical points which approach Landau pinch surfaces, which do not intersect the physical domain of integration, and which associate to pseudo-hidden regions. 

Based on our main proposition and conjecture we are also able to prove a rather interesting proposition which shows that the number of region master integrals, when summed over all regions, is less than or equal to the total number of master integrals of the full topology.

Furthermore, we propose that hidden regions fall into three types of increasing complexity: simple, nested and degenerate. For simple and nested regions, we prove a proposition which allows us to extract the overall scaling in $\lambda$ from the critical point data alone. While we expect this proposition to break down for degenerate regions, we have not yet encountered any degenerate regions in all the examples we studied. 

Our proof-of-concept \textsc{Mathematica} implementation~\githubrepo{} automatically extracts the scaling exponents of the critical points and identifies the corresponding regions. For pinch regions, it applies the tests of \cref{sec:alpha_pos} to distinguish hidden from pseudo-hidden regions. 

We employ the algorithm to study 11 examples, ranging from 1 to 3 loops, and with up to 5 external legs. In particular, we revisit a number of hidden region examples previously explored by Gardi and collaborators in two recent papers \cite{Gardi:2026mcx,Gradi:2026_SC}. In all cases studied, we correctly identified the hidden regions from the critical points. Our algorithm is also capable of reproducing the correct overall scalings in all cases. While the performance of our algorithm was sufficient for the cases studied, a couple of the most complicated 4-loop integrals with hidden regions were still out of reach for the moment. We have several ideas for improving this algorithm in the future. 

Critical points can, at least conjecturally, identify all facet and hidden regions in the Lee--Pomeransky representation. How to compute the contributions of hidden regions efficiently remains an open question. Previous approaches to do this \cite{Jantzen:2012mw,Gardi:2024axt,Ananthanarayan:2018tog} were mostly based on using sector decomposition to dissect the integration domain to map pinch surfaces to the integration boundary in each sector. An alternative -- and possibly more efficient -- approach would be to transform directly into the intrinsic and normal coordinates which we denoted $(\bs \rho, \bs {\hat\zeta})$ in this work. In particular for simple regions (which cover all but one example we studied), such coordinates are fairly straightforward to construct. While we have made heavy use of this construction in our proofs, we have not yet used these coordinates to compute a hidden region, a task we leave to future work. In the same vein it would be interesting to identify explicit coordinates for the nested case, and going beyond, to identify the possible existence of degenerate regions in Feynman integrals.

Beyond the problem of identifying regions, the region-critical-point correspondence also identifies a deeper mathematical correspondence which is fascinating in its own right. We believe our work is just a first step in understanding it. We also suspect that this correspondence could ultimately lead to an elegant proof of the MoR, which has the completeness of the set of regions built into it from the start.

\acknowledgments
We are aware of similar work on the correspondence between regions and critical points by Pavel Novichkov, and we thank him for coordinating his submission with us. 

We thank Einan Gardi, Andrew McLeod, and Laura Walsh for helpful and stimulating discussions. S.F.S.~would like to thank Bernd Sturmfels for related collaboration. G.C.~wishes to thank Bernd Sturmfels and the Max Planck Institute for Mathematics in the Sciences for hospitality, where this work was initiated. 

The research of G.C.~and F.H.~was supported by the United Kingdom Research and Innovation grant UKRI FLF MR/Y003829/1. The research of E.U.~and F.H.~was supported by the ERC Consolidator Grant 101169614. The work by F.H., G.C., E.U.~and K.B.~was further supported by the STFC Consolidated Grants ST/X000494/1 and ST/X000699/1. The research of S.F.S.~was supported by the European Research Council through the synergy grant UNIVERSE+, 101118787. 
$\!\!$ \begin{scriptsize}Views~and~opinions expressed
are however those of the authors only and do not necessarily reflect those of the European Union or the 
European
Research Council Executive Agency. Neither the European Union nor the granting authority
can be held responsible for them.\end{scriptsize}

We acknowledge the use of AI models, Claude Opus 5.5, Fable 5.2 and GPT Astra 6.3, which assisted with writing, coding and mathematical derivations.
\appendix
\section*{Appendix}

\section{Proof of \texorpdfstring{\Cref{prop:exponent}}{Proposition \ref{prop:exponent}} and \texorpdfstring{\Cref{cor:exponent}}{Corollary \ref{cor:exponent}}}

As stated, \cref{eq:eRgen} holds for any hidden region which does not require nested scalings. If there is nesting, iterative expansion around the nested pinch surfaces $S_R'\subset S_R$ needs to be performed and, in this case, the sum over normal coordinate scaling vectors goes beyond those normal to the largest pinch surface $S_R$. To incorporate this we write the generalisation of \cref{eq:eRgen} as
\begin{equation}\label{eq:eRgenG}
e_R=\boldsymbol u_R\cdot\boldsymbol\nu-\tfrac d2\,h_R+\textstyle\sum_j v_{R,j}\,,
\end{equation}
i.e., we drop the bounds in the sum. What we wish to show is that
\begin{equation}\label{eq:detM_app}
\det M=\lambda^{-2\sum_jv_{R,j}}\,\big[\,m_0+o(1)\big]\,,\qquad m_0\neq0\,,
\end{equation}
where $o(1)$ indicates terms which vanish for $\lambda\to0$. The limit in \cref{eq:eRcrit} is then $-2\sum_jv_{R,j}$, so that \cref{eq:eRcrit} becomes \cref{eq:eRgenG}. We also have to show that $\bs u_R=\bs a$ and $h_R=-a_0$. Now let $\bs x'=(\bs\rho,\hat{\bs\zeta})$ be the variables of the region, $\bs x=\bs y(\bs x',\lambda)$, with
the rescaled normal coordinates $\zeta_j=\lambda^{v_{R,j}}\hat\zeta_j$. In these variables $\bs x=\lambda^{\bs u_R}(\bs\sigma(\bs\rho)+o(1))$, and with
\cref{eq:pinchlead} we then have
\begin{equation}\label{eq:PhiR_app}
\Phi=\big(\bs u_R\cdot\bs\nu-\tfrac d2\,h_R\big)\log\lambda+\Phi_R^P(\bs x')+o(1)\,,\qquad
\Phi_R^P=\bs\nu\cdot\log\bs\sigma(\bs\rho)-\tfrac d2\,\log P_R(\bs\rho,\hat{\bs\zeta})\,.
\end{equation}
Note that the first term of \cref{eq:PhiR_app} does not depend on $\bs x'$, and that $\Phi_R^P$ is the logarithm of the leading integrand of the region. The corrections are understood to be uniform in a complex neighbourhood of the point considered, so that $\Phi$ in
\cref{eq:PhiR_app} can be differentiated. By assumption the critical point has a limit, $(\bs x')^*\to(\bs x'_0)^*$,
which is a non-degenerate critical point of $\Phi_R^P$. Since $P_R\big((\bs x'_0)^*\big)$ is finite and non-zero, we have
$\bs x^*=\lambda^{\bs u_R}(\bs\sigma(\bs\rho_0)+o(1))$ and $\G(\bs x^*)=\lambda^{h_R}\big(P_R\big((\bs x'_0)^*\big)+o(1)\big)$.
Comparing with \cref{eq:puiseux} gives $\bs a=\bs u_R$ and $-a_0=h_R$.

It turns out that at a critical point the second derivatives of a function transform as a tensor. This can be seen as follows. Defining
$K_{ia}=\partial\log x_i/\partial x'_a$, and using the chain rule we obtain 
\begin{equation}\label{eq:tensor_app}
\frac{\partial^2\Phi}{\partial x'_a\,\partial x'_b}\bigg|_{(\bs x')^*}
=\sum_{i,j}K_{ia}\,M_{ij}\,K_{jb}
+\sum_i\frac{\partial\Phi}{\partial\log x_i}\bigg|_{\bs x^*}\frac{\partial^2\log x_i}{\partial x'_a\,\partial x'_b}\,,
\end{equation}
and the last term vanishes by the critical point equations. The left-hand side tends to the Hessian of $\Phi_R^P$ at $(\bs x'_0)^*$, whose determinant is
finite and non-zero (not to be confused with the Hessian of $\G_R$ which has zero directions). The columns of $K$ which belong to $\bs\rho$ are finite, and the column of $\hat\zeta_j$ is
$\lambda^{v_{R,j}}\,\partial\log\bs x/\partial\zeta_j$. Hence
\begin{equation}\label{eq:detK_app}
\det K=\lambda^{\sum_jv_{R,j}}\,\big[\,k_0+o(1)\big]\,,\qquad
k_0=\det\frac{\partial\log(\bs\sigma+\bs\eta)}{\partial(\bs\rho,\bs\zeta)}\bigg|_{(\bs\rho_0,\bs 0)}\neq0\,,
\end{equation}
where $k_0$ is the Jacobian of the unrescaled coordinates at the limit point. The determinant of \cref{eq:tensor_app} now gives
\cref{eq:detM_app} with $m_0=\det(\Phi_R^P)''\big((\bs x'_0)^*\big)/k_0^2$. \hfill$\square$

The assumption fails if the critical point of $\Phi_R^P$ is degenerate, for example if $\G_R$ vanishes to higher than
second order in a normal direction. Then $m_0=0$ and $\det M$ has a different power of $\lambda$.

\subsection*{Proof of \cref{cor:exponent}}

By \cref{eq:eRcrit} it suffices to show that $\det M\propto\lambda^{-c_R(h_R-p_R)}$ in a simple region. We compute
the second derivatives of $\Phi$ at the critical point in coordinates adapted to $S_R$, and use the critical-point
equations for the first derivatives.

\paragraph{The expansion.}
Let $\bs x=\lambda^{\bs u_R}(\bs\sigma+\bs\eta)$ as in \cref{eq:etaexp}, and let $(\bs\rho,\bs\zeta)$ be local
coordinates for $\bs\sigma+\bs\eta$ near $\bs\sigma^*$, with $N-c_R$ coordinates $\bs\rho$ along $S_R$ and $c_R$
normal coordinates $\bs\zeta$. As in the proof of \cref{prop:exponent}, $\bs\zeta$ are the unrescaled normal
coordinates and $\hat{\bs\zeta}=\lambda^{-\kappa_R/2}\bs\zeta$ the rescaled ones, so that
$\bs x'=(\bs\rho,\hat{\bs\zeta})$. Here we differentiate with respect to the unrescaled coordinates, so that the
powers of $\lambda$ appear in the second derivatives and not in $K$. We write $\partial_a$ for the derivative with
respect to any of the coordinates $(\bs\rho,\bs\zeta)$. In a simple
region
\begin{equation}\label{eq:start_app}
\lambda^{-p_R}\,\G=\tfrac12\,\bs\zeta^{T}\big[H_\perp(\bs\rho)+o(1)\big]\,\bs\zeta
+\lambda^{\kappa_R}\,\big[g_\kappa(\bs\rho)+o(1)\big]+\mathcal O(\zeta^3)\,,
\end{equation}
where
\begin{equation}\label{eq:Hperp_app}
H_\perp(\bs\rho)=\frac{\partial^2\G_R}{\partial\bs\zeta\,\partial\bs\zeta}\bigg|_{S_R} \,,
\end{equation}
is the Hessian of $\G_R$ in the normal directions, a $c_R\times c_R$ matrix. On $S_R$ the first derivatives of
$\G_R$ vanish, so that its second derivatives transform as a tensor: in the coordinates $(\bs\zeta,\bs\rho)$ the
Hessian $H_R$ of \cref{eq:hessian} consists of the block $H_\perp$ for $\bs\zeta$ and of zeros elsewhere, because
$\G_R$ and its gradient vanish identically along $S_R$. Hence $H_\perp$ is invertible for $\mathrm{rank}\,H_R=c_R$.
The two terms of \cref{eq:start_app} are of the same order for $\bs\zeta\sim\lambda^{\kappa_R/2}$, the width of the region. The origin of $\bs\zeta$ is the centre
of the region, the point where the normal derivatives of $\G$ vanish, which approaches $S_R$ for $\lambda\to0$. With
this choice there is no term linear in $\bs\zeta$; for
$\kappa_R=1$ \cref{eq:start_app} is \cref{eq:etaexp} with $\bs\eta$ shifted by a term of the order $\lambda$.

\paragraph{The critical point.}
In the coordinates $(\bs\rho,\bs\zeta)$ the critical-point equations are
\begin{equation}\label{eq:crity_app}
\partial_a\Phi=\sum_i\nu_i\,K_{ia}-\frac d2\,\frac{\partial_a\G}{\G}=0\,,\qquad
K_{ia}=\partial_a\log x_i\,,
\end{equation}
with a finite matrix $K$ for $\lambda\to0$: at the critical point the gradient of $\G$ is as small as $\G$ itself.
Since $\G(\bs x^*)$ is of the order $\lambda^{h_R}=\lambda^{p_R+\kappa_R}$, \cref{eq:kappadef}, and
$\partial\G/\partial\bs\zeta=\lambda^{p_R}\,[H_\perp+o(1)]\,\bs\zeta$, the normal components of \cref{eq:crity_app}
give
\begin{equation}
\label{eq:centre_app}
\bs\zeta^*=\mathcal O(\lambda^{\kappa_R})\,,
\end{equation}
and therefore, by \cref{eq:start_app},
\begin{equation}
\label{eq:leadingGonCritPt_app}
\G(\bs x^*)=\lambda^{p_R+\kappa_R}\,\big[g_\kappa(\bs\rho_0)+o(1)\big]\,,
\end{equation}
with $\bs\rho_0$ the limit of $\bs\rho^*$ and $\bs\sigma^*=\bs\sigma(\bs\rho_0)$. Since $\G(\bs x^*)$ is exactly of
the order $\lambda^{h_R}$, it follows that $g_\kappa(\bs\rho_0)\neq0$, in accordance with the second condition of
\cref{cor:exponent}. The components of \cref{eq:crity_app} along $S_R$ become
$\partial\Phi_R^P/\partial\bs\rho=0$ at $(\bs x'_0)^*=(\bs\rho_0,\bs 0)$, where $\Phi_R^P$ is the function in
\cref{eq:PhiR_app}, for $P_R$ as in \cref{eq:simple}
\begin{equation}\label{eq:PhiRsimple_app}
\Phi_R^P=\bs\nu\cdot\log\bs\sigma(\bs\rho)
-\tfrac d2\,\log\!\Big[\tfrac12\,\hat{\bs\zeta}^{T}H_\perp(\bs\rho)\,\hat{\bs\zeta}+g_\kappa(\bs\rho)\Big]\,.
\end{equation}
The Hessian of $\Phi_R^P$ at $(\bs x'_0)^*$ is block diagonal, with a normal and a tangential block,
\begin{equation}\label{eq:PhiRblocks_app}
\begin{aligned}
(\Phi_R^P)''_\perp&=\frac{\partial^2\Phi_R^P}{\partial\hat{\bs\zeta}\,\partial\hat{\bs\zeta}}\bigg|_{(\bs x'_0)^*}
=-\frac d2\,\frac{H_\perp(\bs\rho_0)}{g_\kappa(\bs\rho_0)}\,,\\
(\Phi_R^P)''_\parallel&=\frac{\partial^2\Phi_R^P}{\partial\bs\rho\,\partial\bs\rho}\bigg|_{(\bs x'_0)^*}
=\frac{\partial^2}{\partial\bs\rho\,\partial\bs\rho}
\Big[\bs\nu\cdot\log\bs\sigma-\tfrac d2\,\log g_\kappa\Big]_{\bs\rho_0}\,.
\end{aligned}
\end{equation}

\paragraph{The second derivatives.}
At the critical point \cref{eq:start_app,eq:centre_app} give
\begin{equation}\label{eq:d2G_app}
\frac{\partial^2\G}{\partial\bs\zeta\,\partial\bs\zeta}=\lambda^{p_R}\,\big[H_\perp+o(1)\big]\,,\quad
\frac{\partial^2\G}{\partial\bs\zeta\,\partial\bs\rho}=\mathcal O\big(\lambda^{p_R+\kappa_R}\big)\,,\quad
\frac{\partial^2\G}{\partial\bs\rho\,\partial\bs\rho}
=\lambda^{p_R+\kappa_R}\,\Big[\frac{\partial^2g_\kappa}{\partial\bs\rho\,\partial\bs\rho}+o(1)\Big]\,.
\end{equation}
The second equation follows because $\partial_\rho H_\perp\,\bs\zeta^*$ is of the order $\lambda^{\kappa_R}$. The second derivatives of
$\Phi=\bs\nu\cdot\log\bs x-\tfrac d2\log\G$ are
\begin{equation}\label{eq:d2Phi_app}
\partial_a\partial_b\Phi
=\sum_i\nu_i\,\partial_a\partial_b\log x_i
-\frac d2\,\frac{\partial_a\partial_b\G}{\G}
+\frac d2\,\frac{\partial_a\G\;\partial_b\G}{\G^2}\,.
\end{equation}
As $\lambda\to0$ the first term is finite, and so is the last one by \cref{eq:crity_app}. In the middle term we divide
\cref{eq:d2G_app} by $\G(\bs x^*)$ of \cref{eq:leadingGonCritPt_app}. Only the normal block grows:
\begin{equation}\label{eq:blocks_app}
\frac{\partial^2\Phi}{\partial(\bs\zeta,\bs\rho)\,\partial(\bs\zeta,\bs\rho)}\bigg|_{\bs x^*}=
\begin{pmatrix}
\lambda^{-\kappa_R}\,\big[(\Phi_R^P)''_\perp+o(1)\big] & \mathcal O(1)\\[1mm]
\mathcal O(1) & (\Phi_R^P)''_\parallel+o(1)
\end{pmatrix},
\end{equation}
where the first block belongs to $\bs\zeta$ and the second to $\bs\rho$, and $(\Phi_R^P)''_\perp$,
$(\Phi_R^P)''_\parallel$ are the two blocks of \cref{eq:PhiRblocks_app}.

\paragraph{The determinant.}
The finite off-diagonal blocks of \cref{eq:blocks_app} change its determinant only at the relative order
$\lambda^{\kappa_R}$, so that
\begin{equation}\label{eq:detblocks_app}
\det\frac{\partial^2\Phi}{\partial(\bs\zeta,\bs\rho)\,\partial(\bs\zeta,\bs\rho)}\bigg|_{\bs x^*}
=\lambda^{-c_R\kappa_R}\,\Big[\det(\Phi_R^P)''_\perp\,\det(\Phi_R^P)''_\parallel+o(1)\Big]\,.
\end{equation}
The product of the two determinants is $\det(\Phi_R^P)''\big((\bs x'_0)^*\big)$, which is non-zero by the assumption of
\cref{prop:exponent}. At a critical point
\cref{eq:tensor_app} holds in any coordinates, and $\det K$ has a finite, non-zero limit, since the coordinates
$(\bs\rho,\bs\zeta)$ are not rescaled. Hence
\begin{equation}\label{eq:detMsimple_app}
\det M\propto\lambda^{-c_R\kappa_R}=\lambda^{-c_R(h_R-p_R)}\,,
\end{equation}
and \cref{eq:eRcrit} gives \cref{eq:eRsmooth}. \hfill$\square$

\bibliographystyle{JHEP}
\bibliography{biblio}

\end{document}